\documentclass[11pt,letterpaper]{article}
\usepackage[T1]{fontenc}
\usepackage{lmodern}
\usepackage{amsmath,amssymb,amsthm,mathtools}
\usepackage[margin=1.10in,top=1.04in,bottom=1.08in,headheight=15pt,headsep=15pt]{geometry}
\usepackage{booktabs,array,microtype,xcolor,fancyhdr}
\definecolor{ink}{HTML}{193D56}
\definecolor{link}{HTML}{006D70}
\usepackage[colorlinks,linkcolor=link,citecolor=link,urlcolor=link,
 pdfauthor={Tomer Stav},pdftitle={A strict dimension hierarchy for quantum information curves on three letters},
 pdfsubject={Quantum information theory}]{hyperref}
\usepackage{bookmark}
\newtheorem{theorem}{Theorem}
\newtheorem{lemma}[theorem]{Lemma}
\newtheorem{proposition}[theorem]{Proposition}
\newtheorem{corollary}[theorem]{Corollary}
\theoremstyle{definition}

\newcommand{\R}{\mathbb R}
\newcommand{\E}{\mathbb E}
\newcommand{\X}{\mathcal X}
\newcommand{\T}{\mathcal T}
\newcommand{\F}{\mathcal F}
\newcommand{\one}{\mathbf 1}
\newcommand{\dd}{\,\mathrm d}
\newcommand{\given}{\mid}
\newcommand{\norm}[1]{\lVert#1\rVert}

\newcommand{\arx}[1]{\href{https://arxiv.org/abs/#1}{\mbox{arXiv:#1}}}
\DeclareMathOperator{\Tr}{Tr}
\DeclareMathOperator{\diag}{diag}
\DeclareMathOperator{\conv}{conv}

\begin{document}
\begin{center}
{\LARGE\bfseries\color{ink}A strict dimension hierarchy for quantum\\[3pt]
information curves on three letters\par}
\vspace{11pt}
{\large Tomer Stav\par}
\vspace{4pt}
{\small December 27, 2026\par}
\end{center}
\thispagestyle{plain}
\renewenvironment{abstract}
  {\small\begin{center}\bfseries Abstract\end{center}\vspace{-.5em}}
  {\par}
\begin{abstract}
A classical input $X$ is encoded in a quantum memory $F$ and observed through two noisy channels with outputs $Y$ and $Z$. How large must the memory be to maximize the difference $I(F;Y)-I(F;Z)$? For a binary input, a classical bit always suffices. We show that adding just one more input letter changes the answer fundamentally. The required quantum dimension can be arbitrarily large, even when classical storage is free.

More precisely, for every full-support prior on an alphabet of at least three letters and every $k\geq 1$, we construct a pair of strictly positive observation channels for which no memory with quantum blocks of dimension at most $k$ can achieve a positive difference, whereas a single $(k+1)$-dimensional memory can. This separation holds even when the choice of quantum block may depend on the input. Each channel requires only $O(k^2)$ outputs, and all posterior distributions can be made arbitrarily close to the prior.

The construction establishes a strict hierarchy of quantum information curves that persists under convexification and closure. To complement the general result, we give two explicit examples on three uniformly distributed letters, with computer-assisted proofs of advantages exceeding $0.00124$ nats for a qubit over arbitrary classical memories and $0.001805934$ nats for a qutrit over qubits with arbitrary finite classical flags.
\end{abstract}

\section{Introduction}\label{sec:intro}
Two observers see noisy versions of a classical letter. A third party stores information about it in a quantum memory. Can the first observer share more information with the memory than the second? On three letters, the answer can change at any prescribed quantum dimension above one, even when classical storage is free.

For a classical--quantum channel $R:x\mapsto R_x$ assigning a density matrix to each letter, define its information curve on the probability simplex by
\begin{equation}\label{eq:curve}
 J_R(q)=I_q(X;F)=S\Big(\sum_xq_xR_x\Big)-\sum_xq_x S(R_x),
 \qquad S(A)=-\Tr A\log A .
\end{equation}
Here $F$ is the output of $R$. Let $\Gamma_d$ be the family of curves for output dimension at most $d$. Beigi and Gohari \cite[Problems 3 and 4]{BG} asked how large a memory one needs to optimize a difference of mutual informations and whether the convex hulls $\conv\Gamma_d$ eventually stabilize. We use $\conv$ for finite mixtures.

On two letters the answers differ. A bit suffices for optimization, yet the finite hulls grow strictly at every step. Their closures coincide from dimension two onward. On three or more letters even the closed hulls grow strictly at every step. Thus input size alone cannot bound the optimizing dimension. Bounds depending on all three alphabet sizes and finite attainment for a fixed law remain open here.

We also allow a classical register, called a \emph{flag}, to select a quantum block with probabilities depending on the input. Learning the flag changes the prior seen by the block. Our comparison accounts for both the flag and the conditional states. With such flags, three letters are necessary and sufficient for a finite test to separate adjacent block sizes after closure, starting at block size one.

\clearpage
\subsection{Model and main theorem}
Our channels have finite alphabets and finite-dimensional memories. We use natural logarithms and $0\log 0=0$. Let $p$ be a full-support prior on $\X$. A classical observation $O$ has a channel $W_O(o\given x)$, marginal $p_o$ and posterior $q_o=p_{X\given O=o}$. For two observations $Y,Z$ put
\begin{equation}\label{eq:score}
 \Delta(R)=I(F;Y)-I(F;Z),\qquad F-X-(Y,Z).
\end{equation}
We may sample $Y,Z$ independently conditional on $X$. Only the two marginal channels enter the score. The Markov condition means that $R_x$ depends on $x$ alone.\footnote{We follow the chain stated in \cite[Problem 3]{BG} and used in its Section 5. The accompanying expression in the problem statement has $XZ$ in place of $YZ$. If $Y$ is a fair bit independent of $X$ and $Z$ is constant, setting $F=Y$ passes the printed $XZ$ test but fails the chain. The intended $YZ$ test gives $I(F;YZ\mid X)=0$. For classical $X,Y,Z$, this is equivalent to conditional generation. Indeed this conditional mutual information is the average of $D(R_{xyz}\Vert R_x)$ and each positive-weight term must vanish.}

A \emph{flagged memory of block size at most $k$} has the form
\begin{equation}\label{eq:flags}
 R_x=\bigoplus_{j=1}^b B_{jx},\qquad
 B_{jx}\succeq0,\quad B_{jx}\in\mathbb C^{d_j\times d_j},\quad
 d_j\le k,\qquad \sum_j\Tr B_{jx}=1.
\end{equation}
The decomposition is common to all inputs. The flag $j$ has probability $\Tr B_{jx}$ given $x$. We do not bound $b$. In particular $k=1$ includes every finite classical memory. Write $\F_k$ for the resulting curves. An ordinary memory uses one block. The family $\F_k$ is convex because an independent flag can select among finitely many encoders.

\begin{theorem}[Adjacent separation]\label{thm:main}
Let $|\X|\ge3$, $p_x>0$ for all $x$, $k\ge1$ and $\eta>0$. There are strictly positive classical channels with outputs $Y,Z$ and an ordinary encoding $R^+$ of dimension $m=k+1$ such that
\begin{align}
 \norm{q_o-p}_\infty&<\eta \quad\text{for every output of either channel},\label{eq:local}\\
 \max_{R\text{ as in }\eqref{eq:flags}}\Delta(R)&=0,\qquad
 \Delta(R^+)\ge g>0 .\label{eq:win}
\end{align}
Put $p_*=\min_xp_x$, $K=1024m^4/p_*$ and $\tau=\min(1,\eta)$. Either row of the following table is possible, with its own pair of channels.
\begin{center}
\begin{tabular}{@{}lccc@{}}
\toprule
 & $|Y|$ at most & $|Z|$ at most & Admissible $g$\\
\midrule
Short & $(m+1)(m+2)+1$ & $(m+1)(m+2)+2$ & $\tau^{2m+2}K^{-110m^4}$\\
Extended & $2(m+1)(m+2)+1$ & $2(m+1)(m+2)+2$ & $\tau^{2m+2}K^{-80m^3}$\\
\bottomrule
\end{tabular}
\end{center}
\end{theorem}

The size of the gap depends on the pair. For the uniform ternary prior with $\eta=1$, the extended construction gives about $10^{-2806}$ nats at $k=1$ and $2.073\cdot10^{-10047}$ at $k=2$. Even the corresponding unrestricted optima are below $10^{-2801}$ and $10^{-10041}$ (Section~\ref{sec:scale}). For comparison, the next table gives two other pairs at the same prior, with no locality requirement. Each uses nine outputs for $Y$ and seven for $Z$.
\begin{center}
\begin{tabular}{@{}llcl@{}}
\toprule
Class with maximum zero & Witness & Score in nats & Proof\\
\midrule
Classical memories & Qubit & $>0.00124$ & Appendix~\ref{sec:orbit}\\
Flagged qubits & Qutrit & $>0.001805934$ & Section~\ref{sec:qutrit}\\
\bottomrule
\end{tabular}
\end{center}
The two rows use different channels. In the second, even the probability of each flag may depend on the input letter.

\subsection{A finite test for curves}
For an observation $O$, the chain rule gives
$I(F;O)=J_R(p)-\sum_o p_oJ_R(q_o)$. Define the linear functional
\begin{equation}\label{eq:test}
 \mathcal L(f)=\sum_z p_z f(q_z)-\sum_y p_y f(q_y).
\end{equation}
Then $\mathcal L(J_R)=\Delta(R)$. Each posterior law has barycenter $p$, so $\mathcal L$ annihilates all affine functions. It is continuous for pointwise convergence and has norm at most two in the supremum norm.

\begin{corollary}[Nonstabilization]\label{cor:hull}
For every $k\ge1$ and $|\X|\ge3$,
$\conv\Gamma_k\subsetneq\conv\Gamma_{k+1}$. Strict inclusion also holds after pointwise closure and after uniform closure. More precisely, for the pair in Theorem~\ref{thm:main}, every $f$ in the pointwise closure of $\F_k$ satisfies at least one of
\begin{align*}
 f(q_y)-J_{R^+}(q_y)&\ge g/2 &&\text{for some }y,\\
 J_{R^+}(q_z)-f(q_z)&\ge g/2 &&\text{for some }z .
\end{align*}
\end{corollary}
\begin{proof}
By linearity and continuity $\mathcal L(f)\le0$. If both conclusions failed, the two weighted averages in $\mathcal L(J_{R^+}-f)$ would sum, with their indicated signs, to less than $g$. This contradicts \eqref{eq:win}. The witness already belongs to $\Gamma_{k+1}$, while $\Gamma_k\subseteq\F_k$. Zero padding proves nesting and uniform convergence implies pointwise convergence.
\end{proof}

The finite set of posteriors is chosen before $f$. Which posterior detects the error may depend on $f$. The same proof gives strict inclusions for the flagged families themselves, since $J_{R^+}\in\F_{k+1}$.

\subsection{Relation to prior work}

\paragraph{Classical versus quantum.}
Beigi and Gohari \cite[Theorems 3 and 4]{BG} separated quantum from classical memories using 24 input letters and four quantum levels. They also treated binary inputs with a qubit. Fanizza's violation of the Zhang--Yeung inequality conditioned on a qubit \cite[Theorem 1.1]{Fanizza} yields a qubit advantage on six input letters.

Let $X=(A,B,C,D)$ range over the six strings in \cite[Eq.~(3.1)]{Fanizza}, with the probabilities given there. Write the Zhang--Yeung functional and its conditional version as
\[
 \mathcal Z=\sum_J c_J H(X_J),\qquad
 \mathcal Z_F=\sum_J c_J H(X_J\mid F),
\]
where $X_J$ is the subtuple indexed by $J$ and $H(X_J\mid F)=S(X_J F)-S(F)$. The positive coefficients in \cite[Eq.~(1.4)]{Fanizza} sum to 11 and the negative ones to $-11$. For $Y$, choose a positive term independently of $X$ with probability $c_J/11$ and output $(J,X_J)$. For $Z$, do the same for the negative terms with probabilities $-c_J/11$. By the chain rule,
\[
  11\Delta(R)=\sum_J c_J I(F;X_J)=\mathcal Z-\mathcal Z_F .
\]
For classical $F$, Zhang--Yeung gives $\mathcal Z_F\ge0$ by conditioning, with equality for $F=X$. For sufficiently small nonzero $\varepsilon$, Fanizza's qubit has $\mathcal Z_F<0$ and beats the classical maximum $\mathcal Z/11$.

Theorem~\ref{thm:main} gives a zero classical maximum at $k=1$ on just three letters, for every full-support prior and with all posteriors arbitrarily close to it. Proposition~\ref{prop:binary} excludes a qubit advantage over classical memories on two letters. The higher steps compare consecutive quantum dimensions even with free flags.

\paragraph{Fixed instances and compression.}
For a fixed two-qubit state, Ahmed and Smith \cite[Theorem 2]{Ahmed} show that no finite extension attains the squashed entanglement infimum. Wolff et al.\ \cite[Eq.~(G1) and Corollaries 21 and 28]{Wolff} give a fixed binary source whose bottleneck optimum requires unbounded quantum parts even with free classical sectors. A channel compresses nonorthogonal states of $B$ into $C$ and maximizes $I(A;C)$ subject to $I(AE;C)\le H(B)$, where $A$ is the label and $E$ purifies $AB$. Song and Zong \cite{Song} study approximate compression with a binary classical reference. Here the encoder sees the label itself, both observations are classical, and the channel pair varies with $k$.

\paragraph{Operational problems.}
Gray--Wyner coding motivated part of \cite{BG}. In their delayed-choice characterization for quantum Gray--Wyner coding, Polloreno and Smith \cite[Theorem 7 and Proposition 7]{PS} show that restricting the sender's auxiliary memory to finite dimension can change the region even after closure. Our result concerns a single auxiliary in a paired information test and makes no claim about the memory required by a coding scheme.

Iyer et al.\ \cite[Theorem 6.1]{Iyer} prove that for a channel of full Kraus rank with positive symmetric-side-channel-assisted quantum capacity, no finite symmetric side channel attains that capacity. Wilde \cite[Section 8]{Wilde} studies discarded quantum memory in trade-offs for maximally correlated states. Quantum auxiliaries also enter bounds for classical key agreement \cite[Remark 1]{AG}. Sekatski \cite{Sekatski} studies limits on coherent dimension for quantum operations.

\subsection{Proof strategy}
A posterior on a line through $p$ produces a matrix $M+uH$. Its entropy, modulo an affine function, is a positive mixture of scalar functions of $u$. We use several lines whose directions $H_t$ vary affinely with $t$. For the winning encoding the corresponding measures lie on the roots of an explicit degree-$m$ polynomial $G_t$. A smaller encoding faces a compatibility condition across directions. After the \emph{same} positive shift of $M$ in every direction, the matrices obtained by congruence still form an affine pencil. A determinant argument limits how often its extremal eigenvalues can approach the target roots.

A competing encoding can approach a constant one, or its mean can approach a singular matrix. A positive loss for each nonconstant competitor would give no control over either limit. Section~\ref{sec:obstruction} proves a loss bound proportional to a quadratic signal, using a finite sequence of shifts scaled by that signal. Section~\ref{sec:readout} converts the relative bound into two posterior laws. Polynomial integration reduces the number of directions, and matching extra Taylor coefficients improves the gap without increasing the largest inverse power of the step size.
\paragraph{Two routes to separation.}
Sections~\ref{sec:lines}--\ref{sec:readout} prove Theorem~\ref{thm:main} analytically for every $k$. Section~\ref{sec:qutrit} treats a different problem at small dimension. It fixes the channels first and certifies a bound over all qubit blocks by controlling their three traces and the geometry of three Bloch vectors. Readers interested in the explicit pair can go directly to that section after \eqref{eq:block}.

\section{Entropy along a family of matrix lines}\label{sec:lines}

For a positive semidefinite (PSD) matrix $A$ with arbitrary trace, let $\Psi(A)=\Tr A\log A$. For one family of blocks $A_x$ set $M(q)=\sum_x q_xA_x$. Its contribution to $I(F;O)$ is
\begin{equation}\label{eq:block}
 \sum_o p_o\Psi(M(q_o))-\Psi(M(p)).
\end{equation}
Indeed, the spectrum of a classical--quantum state is the union of the spectra of its weighted conditional states. This gives \eqref{eq:block} for a whole encoding, since the classical output entropy cancels. Now $\Psi$ adds on direct sums, so the formula splits across the sectors of \eqref{eq:flags}. Keeping the traces in \eqref{eq:block} accounts for the information carried by the flag itself, even when the normalized states in a block coincide.

\subsection{Tails, moments and entropy}
Integral representations of quantum relative entropy via positive parts and joint spectral measures appear in \cite{Frenkel,HT,Hein,Schmitt}. We derive the three identities we need together. Write $A_+$ for the positive part of a Hermitian matrix.

\begin{lemma}\label{lem:line}
Suppose $-M\preceq H\preceq M$. There is a finite positive measure $\mu$ on $[-1,1]$ such that for both $\sigma=\pm1$ and all real $z$,
\begin{equation}\label{eq:tail}
 F_\sigma(z):=\Tr(\sigma H-zM)_+=\int(\sigma x-z)_+\dd\mu(x).
\end{equation}
For $s>0$ put $W(s)=(M+sI)^{-1/2}H(M+sI)^{-1/2}$. For integers $q\ge2$,
\begin{equation}\label{eq:mom}
 \int x^q\dd\mu(x)=(q-1)\int_0^\infty\Tr\big(W(s)^q\big)\dd s .
\end{equation}
Finally, with $h(v)=(1+v)\log(1+v)-v$, there exists $b\in\R$ such that
\begin{equation}\label{eq:line}
 \Psi(M+uH)=\Psi(M)+bu+\int h(ux)\dd\mu(x),\qquad |u|\le1.
\end{equation}
\end{lemma}

\begin{proof}
The variational formula $\Tr A_+=\max_{0\preceq E\preceq I}\Tr EA$ shows that $F_+$ is convex. It is zero for $z\ge1$ and equals $\Tr H-z\Tr M$ for $z\le-1$. Its distributional second derivative $\mu$ is positive, supported on $[-1,1]$, and has mass $\Tr M$. Integrating back from the right gives \eqref{eq:tail} for the plus sign. Comparison on the left gives first moment $\Tr H$. For the other sign use $F_-(z)=F_+(-z)-\Tr H-z\Tr M$.

Congruence gives $-I\preceq W(s)\preceq I$. By the law of inertia, for $z>0$ the number of eigenvalues of $\sigma W(s)$ above $z$ equals the number of eigenvalues of $\sigma H-zM$ above $zs$, counting multiplicities. Integrating this count over $s>0$ gives $F_\sigma(z)/z$. Integration against $qz^{q-1}\dd z$ now yields
\[
 \int_0^\infty \Tr\big((\sigma W(s))_+^q\big)\dd s
 =q\int_0^1z^{q-2}F_\sigma(z)\dd z
 =\frac1{q-1}\int(\sigma x)_+^q\dd\mu(x).
\]
Here $\int_0^1z^{q-2}(x-z)_+\dd z=x_+^q/[q(q-1)]$ for $|x|\le1$. Tonelli's theorem applies on each sign separately, giving \eqref{eq:mom} and absolute integrability also for odd powers.

Both $M\pm H$ vanish on $\ker M$ since their positive quadratic forms sum to zero there. Compress to the support of $M$ for differentiation, with the zero case immediate. Put $A=M+uH$ for $|u|<1$. The resolvent representation
\[
 \log A=\int_0^\infty\big((1+s)^{-1}I-(A+sI)^{-1}\big)\dd s
\]
gives the derivative $\Tr H(\log A+I)$ of $\Psi(A)$, using $\int_0^\infty A(A+sI)^{-2}\dd s=I$. Differentiating again and using cyclicity,
\[
 \frac{\mathrm d^2}{\mathrm du^2}\Psi(A)
 =\int_0^\infty\Tr\big[W(s)^2(I+uW(s))^{-2}\big]\dd s
 =\int\frac{x^2}{1+ux}\dd\mu(x).
\]
On $|u|\le c<1$ the differentiated resolvents are bounded near zero on this support and decay as $O(s^{-2})$ at infinity. For the last equality expand the inverse square and apply \eqref{eq:mom}. The sum in absolute value is dominated by $(1-c)^{-2}\Tr W(s)^2$, which is integrable. The final expression is the second derivative of the integral in \eqref{eq:line}. Values and first derivatives at zero determine the affine part. Continuity gives both endpoints.
\end{proof}

If $H_t$ is affine in $t$ on an interval with $M$ fixed, then $\int x^q\dd\mu_t$ is a polynomial of degree at most $q$ in $t$. For fixed $s$ the trace in \eqref{eq:mom} is such a polynomial. Interpolate it at $q+1$ distinct fixed times before integrating the finite interpolation identity. Absolute integrability at those times suffices.

\subsection{The target spectrum}\label{sec:target}
Keep the notation of Theorem~\ref{thm:main}. Choose three letters $1,2,3$. Write $e_i$ for the coordinate vectors in $\R^{\X}$ and $\one$ for the all-ones column in $\R^m$. Define
\begin{align*}
 v&=(1,2,\ldots,m-1,-m(m-1)/2),&
 D_0&=\diag(v),& B&=\one\one^*-I,\\
 \alpha&=p_*/8,&\beta&=1/(8m^3),&
 \lambda&=m\alpha\beta=16m^2/K .
\end{align*}
For $0<t<1/(8m)$ set $V_t=\alpha(e_1-e_3+t(e_2-e_3))$. The coordinates sum to zero and have modulus below $p_*/4$. For any one sector with matrices $A_x\succeq0$ put
\begin{equation}\label{eq:pencil}
 M=\sum_xp_x A_x,\qquad H_t=\sum_xV_t(x)A_x .
\end{equation}
Then $-M\preceq H_t\preceq M$. Write $\mu_t$ for the corresponding line measures.

The winning encoding is
\begin{equation}\label{eq:winningstates}
\begin{aligned}
 R^+_3&=I/m-\beta(p_1D_0+p_2B),&
 R^+_1&=R^+_3+\beta D_0,\\
 R^+_2&=R^+_3+\beta B,& R^+_i&=R^+_3\quad (i\notin\{1,2,3\}).
\end{aligned}
\end{equation}
Both perturbations are traceless. Each state's deviation from $I/m$ in operator norm is at most $\beta(\norm{D_0}+\norm B)\le1/(8m)$. These positive definite states have mean $I/m$ and $mH_t=\lambda(D_0+tB)$. Thus \eqref{eq:tail} gives the empirical eigenvalue law of $\lambda(D_0+tB)$ for $\mu_t$.

Put $P(z)=\prod_j(z-v_j)$ and
\begin{equation}\label{eq:G}
 G_t(x)=K^m\det(xI-\lambda(D_0+tB))
 =(K\lambda)^m\big[P(x/\lambda+t)-tP'(x/\lambda+t)\big].
\end{equation}
The identity follows by expanding a rank-one update off the poles and then by polynomial identity. Let $r_{tj}$ be the roots. Since $\norm{tB}<1/8$, we have $7\lambda/8\le |r_{tj}|\le1$. Define
\begin{equation}\label{eq:SL}
 S_t=\int x^2\dd\mu_t,\qquad L_t=\int x^2G_t(x)^2\dd\mu_t .
\end{equation}
For \eqref{eq:winningstates} the loss $L_t$ vanishes while the signal $S_t\ge K^{-2}$. For any block $S_t,L_t$ are polynomials in $t$ of degrees at most two and $D=2m+2$, respectively. Indeed $G_t$ has total degree $m$ in $(x,t)$, so a monomial $t^j x^\ell$ of its square contributes degree at most $j+\ell+2$ after multiplication by $x^2$ and integration.

\section{A uniform obstruction for smaller blocks}\label{sec:obstruction}
Let $d_0=km+1$ and $N=2d_0$. For integers $n\ge2$ use
\begin{equation}\label{eq:grid}
 \T_n=\left\{\frac{1+\cos((2i-1)\pi/(2n))}{16m}:1\le i\le n\right\}.
\end{equation}
On $\T_N$ distinct times are separated by at least $1/(4mN^2)\ge K^{-2}$ since consecutive cosine values differ by $2\sin(i\pi/N)\sin(\pi/(2N))\ge4/N^2$.

\begin{center}
\begin{tabular}{@{}ll@{}}
\toprule
Symbol & Role in the comparison\\
\midrule
$m=k+1$ & Dimension of the winning memory\\
$M,H_t$ & Prior mean and direction for one block\\
$S_t,L_t$ & Quadratic signal and loss against the target roots\\
$N,\ n=m+2$ & Numbers of directions before and after quadrature\\
$D=2m+2,\ \ell$ & Loss degree and number of radial steps\\
$\gamma,\ g$ & Relative loss coefficient and normalized score gap\\
\bottomrule
\end{tabular}
\end{center}
\subsection{Why a relative bound exists}\label{sec:short}

The obstacle is that a sequence of small blocks can have vanishing signal. We first give a proof without constants that $L=\sum_{t\in\T_N}L_t$ is bounded below by a positive multiple of $S=\sum_{t\in\T_N}S_t$. The next subsection quantifies this argument independently.

Suppose otherwise and scale each family in a sequence so that $S=1$ and $L\to0$. Here we test a homogeneous inequality on a single PSD family, so the rescaled matrices need not be states. By \eqref{eq:tail} the signal and loss scale by the same factor. Padding by zeros gives size $k$. The measures $x^2\dd\mu_t$ have mass at most one on a compact interval. On a common subsequence they converge weakly to measures $\kappa_t$ supported on the roots of $G_t$, since their integrals against $G_t^2$ tend to zero. For each $z>0$ both signed tails converge to
\[
 F^\infty_{\sigma,t}(z)=\int(\sigma x-z)_+ x^{-2}\dd\kappa_t(x),
\]
where the integrand extends continuously by zero at $x=0$.

For the countable set $s\in\{1/j:j\ge 1\}$ pass by diagonal extraction to limits $X_t(s)$ of the shifted pencils $(M+sI)^{-1/2}H_t(M+sI)^{-1/2}$. Each is a contraction. For a fixed shift, the same congruence is used at every grid point, so the limiting family is still affine in $t$. Let $\xi_s=\max(0,\lambda_{\max}(\sigma X_t(s)))$ and $r$ be the largest positive signed support point $\sigma x$ of $\kappa_t$, or zero if absent. For $z>\xi_s$, eventually $\sigma H_t-zM\preceq zsI$, giving $F^\infty_{\sigma,t}(z)\le kzs$. For $0<z<\xi_s$, eventually a unit vector has quadratic form greater than $zs$ for $\sigma H_t-zM$, giving $F^\infty_{\sigma,t}(z)\ge zs$. The latter excludes $\xi_s>r$ by taking $z$ between them. The former forces $\liminf_{s\to0}\xi_s\ge r$ since the limiting tail is positive for $0<z<r$.

Along a further subsequence $s\to0$ these limiting pencils converge on the finite grid to one affine pencil $X_t^0$. Whenever $\kappa_t\ne0$, some signed edge is nonzero since no target root is zero. Thus $X_t^0$ has a target eigenvalue there. The elimination in Lemma~\ref{lem:hits} below limits this to $km$ times. Indeed, writing $X_t^0/\lambda=A+tB'$, a coincidence gives a zero of the polynomial $Q$ below at $z=x/\lambda+t$. These nodes are distinct since $t=P(z)/P'(z)$. At a pole missed by the spectrum of $A$, $Q$ is nonzero.

The limiting masses are therefore zero at $N-km\ge3$ times. They are values of one polynomial of degree at most two, by interpolation of the signals at three grid points and passage to the limit. Thus they all vanish, contradicting total mass one.

This proof alone suffices for the separation and output counts. In Section~\ref{sec:readout} take any resulting relative coefficient in $(0,1]$ and then choose the step sufficiently small. The error decreases with a positive power of that step and the highest inverse power fixes the signs of the weights. The explicit gap and the approximation rate require quantitative bounds.

\subsection{Quantitative estimates}

We use the scales
\[
 u_0=K^{-1},\qquad a=K^{-5},\qquad \delta=K^{-5m^2}.
\]

\begin{lemma}[Few near coincidences]\label{lem:hits}
Let $X_t=A_0+tB_0$ be a Hermitian pencil of size $k$ with $\norm{X_t}\le1$ on $\T_N$ and $\max_{t\in\T_N}\norm{X_t}>u_0$. Choose an eigenvalue $x_t$ with $|x_t|=\norm{X_t}$ at each time. At most $d_0$ times have either $|x_t|<a$ or $|x_t-r_{tj}|\le3\delta$ for some $j$.
\end{lemma}
\begin{proof}
Two times with norm below $a$ would bound the norm everywhere on the grid by $2K^2a\le u_0$ by affine interpolation. It remains to exclude $km+1$ near coincidences.

\emph{Separation of target nodes.}
The translated numbers $z=r_{tj}/\lambda+t$ are eigenvalues of $D_0+t\one\one^*$. The min--max principle places one in each interval of radius $mt\le1/8$ around a pole $v_j$. Different neighborhoods are separated by $3/4$. In one neighborhood write $h=z-v_j$ and $R_0(z)=\sum_{l\ne j}(z-v_l)^{-1}$. No pole is a root of $P-tP'$. Hence
\[
 t=\frac{h}{1+hR_0(z)},\qquad h=\frac{t}{1-tR_0(z)}.
\]
Since $|R_0|,|R_0'|\le2m$, we have $|h|\le1/(6m)$. On the segment joining two such nodes the derivative of $h/(1+hR_0(z))$ has modulus at most $(1+2mh^2)/(1-2m|h|)^2\le4$. Thus nodes from distinct times are separated by at least $K^{-2}/4$.

\emph{Elimination.}
Suppose there are $km+1$ such times $t_i$ with a target root $r_i$ within $3\delta$ of $x_{t_i}$. Set $z_i=r_i/\lambda+t_i$, $A=A_0/\lambda$, $B'=B_0/\lambda$, and
\[
 Q(z)=\det\big((zP'(z)-P(z))I-P'(z)A-P(z)B'\big).
\]
This polynomial has degree at most $km$. At some pole $v_j$ every eigenvalue of $A$ has distance at least $1/2$ from $v_j$. Indeed the $m$ open intervals of radius $1/2$ are disjoint and $A$ has only $k$ eigenvalues. As $|P'(v_j)|\ge1$,
\[
 |Q(v_j)|=|P'(v_j)|^k|\det(v_jI-A)|\ge2^{-k}.
\]
At each exact target node $P(z_i)=t_iP'(z_i)$, so
\[
 |Q(z_i)|=|P'(z_i)|^k\left|\det\big((r_iI-X_{t_i})/\lambda\big)\right|
 \le\delta K^{mk+k}.
\]
Here $|P'(z_i)|\le m(m^2+1)^{m-1}\le K^m$, one determinant factor is at most $3\delta/\lambda$ and all others at most $2/\lambda$. Each Lagrange factor $|(v_j-z_l)/(z_i-z_l)|$ is at most $4K^2(m^2+1)\le K^3$. Interpolation gives
\[
 |Q(v_j)|\le(km+1)\delta K^{mk+k+3km}
 \le K^{-5m^2+4km+k+1}<2^{-k},
\]
a contradiction. Using the exact target nodes avoids any separation assumption on the competing eigenvalues.
\end{proof}

\begin{proposition}[Relative loss]\label{prop:loss}
For every family in \eqref{eq:pencil} of block size at most $k$,
\begin{equation}\label{eq:relative}
 \sum_{t\in\T_N}L_t\ge\gamma\sum_{t\in\T_N} S_t,\qquad \gamma=K^{-26m^3}.
\end{equation}
\end{proposition}
\begin{proof}
Pad to size $k$ with zeros. Write $L=\sum_t L_t$ and $S=\sum_t S_t$. On $|x|\le2u_0$ we have $K|x-r_{tj}|\ge1$ for every root, hence $G_t(x)^2\ge u_0$. If $|x|\ge a$ and $x^2G_t(x)^2<b:=a^2\delta^{2m}$, some root lies within $\delta$ of $x$. Set
\[
 c_0=K^{-2},\quad \rho=\delta K^{-6},\quad
 \Gamma=\min\{u_0/2,\,ba\rho^{2m}c_0/2\}.
\]
Then $8Nkc_0\le1$ and $k\rho\le\delta a/2$. Suppose $L<\Gamma S$. Thus $S>0$. For $i=0,\ldots,2m$ put
\[
 s_i=c_0\rho^i S,\qquad X_{it}=(M+s_iI)^{-1/2}H_t(M+s_iI)^{-1/2}.
\]
The common shift $s_i$ makes each row an affine pencil in $t$. It depends on the block through $S$, so even an arbitrarily weak signal sets its own scale. The shifts are used only in the proof and never to choose the observations. At each entry choose an eigenvalue $x_{it}$ of largest absolute value, breaking ties arbitrarily. Write $\xi=|x_{it}|\le1$. For the tails \eqref{eq:tail} at time $t$ we have
\begin{equation}\label{eq:edges}
 F_\sigma(\xi)\le k\xi s_i\le ks_i\quad(\sigma=\pm1),\qquad
 F_\sigma(\xi)\ge \xi s_i\quad\text{if }\sigma x_{it}=\xi .
\end{equation}
Indeed $\sigma H_t-\xi M\preceq \xi s_i I$. For an attaining sign a nonzero vector from the generalized eigenvalue equation attains equality. Also $L_t\le L<ba s_i/2$.

\emph{Each row has a large entry.}
If all $\xi\le u_0$ in one row, use $G_t^2\ge u_0$ for $|x|\le2u_0$. Outside this interval $x^2\le2(|x|-\xi)$, so both tails in \eqref{eq:edges} together control the integral. Summing gives
\[
 u_0 S\le L+4u_0 Nks_i<u_0S/2+4u_0 Nkc_0S\le u_0S,
\]
a contradiction.

\emph{The radius assigned to a miss.}
Call an entry a miss if $\xi\ge a$ and the signed value $x_{it}$ is farther than $3\delta$ from every root at $t$. Use its attaining sign $\sigma$. For any $\zeta\ge0$ with $F_\sigma(\zeta)\le\delta a s_i/2$, we claim that some target radius $|r_{tj}|$ lies in
\begin{equation}\label{eq:charge}
 (\xi+2\delta,\ \zeta+2\delta].
\end{equation}
Otherwise the pointwise inequality
\[
 b\delta(\sigma x-\xi)_+\le\delta x^2G_t(x)^2+b(\sigma x-\zeta)_+
\]
would hold on $[-1,1]$. For cost $x^2G_t(x)^2\ge b$ use $(\sigma x-\xi)_+\le1$. At lower cost, if $\sigma x>\xi$, there is a root within $\delta$ of $x$. Its signed coordinate $\sigma r_{tj}$ exceeds $\xi-\delta$ and the miss forces it above $\xi+3\delta$. The absence of a radius in \eqref{eq:charge} forces $\sigma x>\zeta+\delta$. This proves the pointwise inequality. On integrating, the left side is at least $b\delta a s_i$ and the right side is strictly smaller by the bounds on $L_t$ and $F_\sigma(\zeta)$.

\emph{Why a radius cannot be reused.} First take $\zeta=1$ and assign the miss the smallest target radius above $\xi+2\delta$. At any later shift $j>i$, $\zeta=|x_{jt}|$ qualifies since $ks_j\le\delta as_i/2$. The assigned radius is therefore at most $\zeta+2\delta$. A miss in that later row would require a radius strictly above $\zeta+2\delta$. This uses the \emph{earlier} sign even when the later extremal eigenvalue has opposite sign. There are at most $m$ distinct radii per column.

By Lemma~\ref{lem:hits}, each row has at least $N-d_0=d_0$ misses. There would be at least $(2m+1)d_0$ misses and at most $mN=2md_0$, an impossibility. Hence $L\ge\Gamma S$. Finally $ba\rho^{2m}c_0/2=K^{-(20m^3+12m+17)}/2\ge\gamma$ for $m\ge2$, and $u_0/2\ge\gamma$. This proves \eqref{eq:relative}, including $S=0$.
\end{proof}

\section{From polynomial loss to classical observations}\label{sec:readout}

We now prove both quantitative versions of Theorem~\ref{thm:main}. There are two reductions. The first decreases the number of lines on which we need to evaluate entropy. The second replaces a polynomial on each line by finitely many entropy evaluations. We keep track of the total mass of the signed coefficients since it determines how much of the gap remains after normalization.

\subsection{Reducing the number of directions}
For $1\le j\le 2n-1$ the average of
$\cos(j(2i-1)\pi/(2n))$ over $1\le i\le n$ vanishes. Pair reflected indices for odd $j$ and use a geometric sum for even $j$. Expanding powers of cosines shows that the average of a polynomial of degree at most $2n-1$ over $\T_n$ is its constant cosine coefficient. This is the equal-weight Gauss--Chebyshev rule. Since $2N-1\ge D$ and $2(m+2)-1\ge D$, the averages of both polynomials in \eqref{eq:SL} agree on $\T_N$ and $\T_{m+2}$. Henceforth put $n=m+2$ and denote this smaller-grid average by a bar. Proposition~\ref{prop:loss} gives
\begin{equation}\label{eq:avgloss}
 \overline L\ge\gamma\overline S
\end{equation}
for every smaller block. The exact integration applies to the moments after the line reduction. The entropy function need not be a polynomial.

\subsection{Matching Taylor coefficients}
Our target on each line is
\[
 f_t(x)=x^2\big(\gamma/2-G_t(x)^2\big)=\sum_{q=2}^D f_{tq}x^q .
\]
Choose the number of steps $\ell$ and the step size $h_0=\tau K^{-r_0}$ by
\begin{equation}\label{eq:step}
 (\ell,r_0)=
 \begin{cases}
 (D,30m^3)&\text{for the short construction},\\
 (2D,16m^2)&\text{for the extended construction}.
 \end{cases}
\end{equation}
Let $\ell_j(z)=\prod_{0\le i\le\ell,\ i\ne j}(z-i)/(j-i)$ be the cardinal interpolation polynomial at $j$. With $[z^q]$ denoting coefficient extraction, set
\begin{equation}\label{eq:weights}
 w_{tj}=\sum_{q=2}^D f_{tq}(-1)^q q(q-1)h_0^{-q}[z^q]\ell_j(z),
 \qquad 0\le j\le\ell .
\end{equation}

\begin{lemma}\label{lem:radial}
For each $t$, $\sum_jw_{tj}=\sum_j j w_{tj}=0$. The weights are positive for odd $j$ and negative for even $j$. They satisfy
\begin{align}
 |w_{tj}|&\le K^{3m+\ell+1} h_0^{-D},\label{eq:weightbound}\\
 \left|\sum_jw_{tj}h(jh_0x)-f_t(x)\right|&\le(\gamma/4)x^2
               \qquad (|x|\le1).\label{eq:err}
\end{align}
\end{lemma}

\begin{proof}
The identity $\sum_j j^q\ell_j(z)=z^q$ for $0\le q\le\ell$ gives both cancellations. Since
\[
 h(v)=\sum_{q\ge2}\frac{(-1)^q v^q}{q(q-1)}\qquad(|v|<1),
\]
it also gives agreement with $f_t$ through degree $\ell$. In the extended construction all coefficients from $D+1$ to $2D$ vanish, yet \eqref{eq:weights} still involves inverse powers of $h_0$ only through $D$.

The sum of absolute coefficients of $G_t$ is at most $K^m2^m$ by its factorization. Thus $\sum_q |f_{tq}|\le K^{3m}$ and $f_{tD}=-K^{2m}$. The sum of absolute coefficients of $\ell_j$ is at most $(\ell+1)!\le K^\ell$, by its product formula and $\ell+1\le K$. Now $D^2\le K$ gives \eqref{eq:weightbound}. As $\ell h_0\le1/2$, the absolute Taylor tail of each evaluation is bounded by $2(\ell h_0)^{\ell+1}x^2$. Multiplying by the weights and summing bounds the error by
\[
 K^{3m+2\ell+3}h_0^{\ell+1-D}x^2\le \tfrac14 K^{-26m^3}x^2 .
\]
Here $2(\ell+1)\le K$, and $r_0(\ell+1-D)\ge26m^3+3m+2\ell+4$ by \eqref{eq:step} for $m\ge2$.

Finally the nonzero terms contributing to $[z^D]\prod_{i\ne j}(z-i)$ have sign $(-1)^{\ell-D}$. At least one survives, since if a factor $z$ occurs we can choose it among the $D$ linear terms. The denominator has sign $(-1)^{\ell-j}$ and modulus $j!(\ell-j)!\le\ell!$. Thus $[z^D]\ell_j(z)$ has sign $(-1)^j$ and modulus at least $K^{-\ell}$. The leading term of \eqref{eq:weights} has sign $(-1)^{j+1}$ and modulus at least $K^{2m-\ell}h_0^{-D}$. All lower terms together have modulus at most $K^{3m+\ell+1}h_0^{1-D}$, which is smaller since $r_0>m+2\ell+1$.
\end{proof}

\subsection{Matching the two barycenters}
\begin{proof}[Completion of the proof of Theorem~\ref{thm:main}]
Place signed mass $w_{tj}/n$ at the posterior
$q_{tj}=p+jh_0 V_t$. The positive and negative parts have the same total mass $T>0$ and the same vector first moment $v_0$, by Lemma~\ref{lem:radial}. Their common mean $v_0/T$ need not equal $p$. Add to each side an atom of mass $T$ at
\[
 q_*=2p-v_0/T
\]
and divide by $2T$. The resulting probability laws have barycenter $p$. All original atoms, their common mean and the reflected atom differ coordinatewise from $p$ by at most $\ell h_0p_*/4<\min(p_*,\eta)$. In particular they are strictly positive.

For each atom of normalized weight $w$ at $q$, use the transition probabilities $wq_x/p_x$. The barycenter condition gives stochastic rows. The output weight and posterior are exactly $w,q$. Use the positive side for $Y$ and the negative side for $Z$. There are $n\ell/2$ odd-index atoms. The even indices have the same count away from zero, and all zero-index atoms merge at $p$. Including the common atom gives the two counts $n\ell/2+1$ and $n\ell/2+2$ as upper bounds.

For one block the signed sum of \eqref{eq:block} before division by $2T$ is
\[
 \frac1n\sum_{t\in\T_n}\sum_{j=0}^{\ell} w_{tj}\Psi(M+jh_0 H_t)
 =\frac1n\sum_{t\in\T_n}\int\sum_j w_{tj}h(jh_0 x)\dd\mu_t(x).
\]
The common atom cancels, as do the affine terms of \eqref{eq:line} separately for each $t$. By \eqref{eq:err} and \eqref{eq:avgloss} the result for any smaller block is at most $3\gamma\overline S/4-\overline L\le-\gamma\overline S/4$. Adding the blocks preserves this inequality. A constant memory attains zero.

For the winning states \eqref{eq:winningstates} we instead obtain at least $\gamma\overline S/4\ge\gamma K^{-2}/4$. The weight bound gives $T\le K^{3m+\ell+2}h_0^{-D}$. After division,
\[
 \Delta(R^+)\ge \frac{\gamma K^{-2}}{8T}
 \ge\tau^D K^{-(26m^3+3m+\ell+6+r_0D)} .
\]
The exponent in parentheses is at most $110m^4$ for the short construction and $80m^3$ for the extended one. These inequalities follow by substitution in \eqref{eq:step} and expansion in $m-2$ with nonnegative coefficients for the differences.
\end{proof}

\subsection{Magnitude of the advantage}\label{sec:scale}

The channels from Theorem~\ref{thm:main} give very small advantages even when the encoder has unlimited finite dimension. Here are bounds for the uniform ternary prior with $\eta=1$. The middle column gives an interval for the witness. The last column bounds the supremum $V$ over \emph{all} finite memory dimensions for that pair.
\begin{center}
\begin{tabular}{@{}lcc@{}}
\toprule
Construction & $\Delta(R^+)$ in nats & Upper bound on $V$\\
\midrule
$k=1$, short & $(1.1936,1.1937)\cdot10^{-7757}$ & $10^{-7752}$\\
$k=1$, extended & $(1.0489,1.0490)\cdot10^{-2806}$ & $10^{-2801}$\\
$k=2$, extended & $(2.0730,2.0731)\cdot10^{-10047}$ & $10^{-10041}$\\
\bottomrule
\end{tabular}
\end{center}

These intervals can be checked using only rational numbers. With $e=K^{-2}$, put
\[
 C=D(D-1)\sum_{j=0}^{\ell}|[z^D]\ell_j(z)|,\qquad
 A_*=\gamma h_0^D/(C K^{2m}).
\]
In row order $C$ equals $8/3$, $15927392/2835$ and $9898049536/637875$.
By the last paragraph of Lemma~\ref{lem:radial}, the ratio of the sum of the lower-order weight magnitudes to the leading magnitude at any node is at most $K^{m+2\ell+1-r_0}\le e$. Thus $2T$, the average total absolute weight before adding the common atom, is within relative error $e$ of $C K^{2m}h_0^{-D}$. The Taylor remainder in that lemma is at most $e\gamma x^2$ by direct substitution for these three rows. Consequently
\[
 A_*\,\overline S_+\frac{1/2-e}{1+e}\ \le\ \Delta(R^+)\ \le\
 A_*\,\overline S_+\frac{1/2+e}{1-e},\qquad
 V\le \frac{A_*}{16}\frac{1/2+e}{1-e}.
\]
Here $\overline S_+=\lambda^2(\Tr D_0^2+3m(m-1)/(2(16m)^2))/m$ follows by averaging the squared target pencil. For the upper bound on $V$, drop the nonnegative loss. For a whole encoding each measure has mass one and support in $[-1/4,1/4]$ since $|V_t(x)|\le p_x/4$. These estimates give the displayed intervals. The scripts \texttt{scales.py} and \texttt{audit\_exact.py} check the arithmetic by direct coefficient extraction and by Newton differences, respectively. They say nothing about the best separation achievable by other channels.

\section{Dimension bounds and the binary boundary}\label{sec:binary}

\subsection{Exact and approximate optimization}
For a given prior and observation pair, write $V$ for the supremum of $\Delta$ over all finite-dimensional encodings. The union of all finite block-size classes has the same supremum, since every such direct sum has finite total dimension.

\begin{corollary}\label{cor:rates}
For a fixed full-support ternary prior and at most $n\ge14$ outputs per channel, any dimension bound sufficient to preserve $V$ for every instance must be at least
\[
 \left\lfloor\frac{\sqrt{4n-7}-3}{2}\right\rfloor .
\]
For the uniform ternary prior, let $B(\varepsilon)$ be the least dimension sufficient to achieve a score at least $V-\varepsilon$ on every finite observation pair, with no output bound. This number is finite for each $\varepsilon>0$, and as $\varepsilon\downarrow0$,
\[
 B(\varepsilon)=\Omega\left(\left(\frac{\log(1/\varepsilon)}
                           {\log\log(1/\varepsilon)}\right)^{1/3}\right).
\]
Both lower bounds remain valid when the budget is the maximum quantum block size and finite classical flags are free.
\end{corollary}
\begin{proof}
The first bound follows by taking the largest integer $m$ satisfying $m^2+3m+4\le n$ in the short construction. In the extended construction use $\eta=1$ and $H=\log(1/\varepsilon)$. For sufficiently large $H$, set
\[
 m=\left\lfloor\left(\frac{H}{160\log(3072H^2)}\right)^{1/3}\right\rfloor .
\]
Then $m\ge2$, $m^4\le H^2$ and $80m^3\log(3072m^4)\le H/2$. The gap is at least $\sqrt{\varepsilon}>\varepsilon$, so block size $m-1$ fails.

For finiteness we give an argument for any fixed finite input alphabet. All curves take values in $[0,\log|\X|]$. If $q,q'$ have total variation distance $v$, split each into a common component of mass $1-v$ and a residual component of mass $v$. The chain rule with the binary mixture label puts each information value between the weighted average of the component values and that average plus the binary entropy $h_2(v)$. Consequently
\[
 |J_R(q)-J_R(q')|\le v\log|\X|+h_2(v)
\]
uniformly in dimension. Compactness of the simplex and this modulus give a finite uniform $\varepsilon/4$-net of actual curves. For example, quantize the curve values on a sufficiently fine finite mesh and keep one representative of each occupied cell. Approximate an encoding within $\varepsilon/2$ of $V$ by a representative and use $\norm{\mathcal L}\le2$. The largest dimension in the net suffices, independently of the observations.
\end{proof}

\paragraph{What the finite examples imply.}
For the uniform ternary prior the extended construction alone excludes block size one for $\varepsilon<49152^{-640}$ and block size two for $\varepsilon<248832^{-2160}$. The explicit examples give much larger gaps. On the pair in Appendix~\ref{sec:orbit}, a qubit beats every classical memory by more than $0.00124$ nats. On a different pair, Theorem~\ref{thm:qutrit} gives
\[
 B(\varepsilon)\ge3\qquad(0<\varepsilon\le 0.001805934),
\]
even with free flags. Indeed, the qutrit score strictly exceeds the upper endpoint while every flagged qubit scores at most zero. In particular $B(0.00124)\ge3$, and an exact budget of at least three is necessary already for $n=9$.

The asymptotic lower bound uses a sequence of instances as the tolerance decreases. The finite-net argument gives no effective upper rate. For comparison, Hirche and Winter \cite{HW} give explicit approximate alphabet bounds for the classical information bottleneck.

\subsection{Classical simulation on two letters}
The next proposition makes precise the minimality of three letters for Theorem~\ref{thm:main}. The scalar representation also follows from \cite[Theorem 1.4]{Hein} by testing with $2t\log|t|+3t$ and cancelling the affine terms, with normalization as in \cite[Theorem 3.3 and Corollary 3.5]{Schmitt}. We derive it from Lemma~\ref{lem:line}.

\begin{proposition}\label{prop:binary}
For binary input, every finite-dimensional information curve lies in the uniform closure of the convex hull of classical binary-output curves. Every finite linear combination of evaluations is maximized over finite-dimensional encodings by a classical bit.
\end{proposition}

\begin{proof}
Write the two states as $M-H,M+H$. The measure $\mu$ of Lemma~\ref{lem:line} is a probability law of mean zero since $\Tr M=1$ and $\Tr H=0$. For prior $((1-u)/2,(1+u)/2)$, the curve is the endpoint interpolation of $\Psi(M\pm H)$ minus $\Psi(M+uH)$. Thus at every $u\in[-1,1]$ the same law gives
\[
 J_R=\int\left[\tfrac{1-u}{2}h(-x)+\tfrac{1+u}{2}h(x)-h(ux)\right]\dd\mu(x).
\]
The affine terms cancel, so this is precisely the mutual information for classical output densities $1-x,1+x$ relative to $\mu$.

To decompose $\mu$, now using $u,v$ for positive coordinates, couple the measures $u\dd\mu(u)$ and $v\dd\mu(-v)$ on $(0,1]$, whose masses agree. For each pair $(u,v)$ use a law on $\{u,-v\}$ with probabilities $v/(u+v),u/(u+v)$ and mix with weight $(1/u+1/v)$ times the coupling measure. Multiplication recovers the original two half-laws. Keep the atom at zero. Each component has mean zero, so the two densities integrate to one on it. The mixture weights are independent of the input.

The curve is thus an average of bit-channel curves. Joint continuity in the bit channel and the prior, on a compact set, gives uniform approximation by finite averages with weights. Any finite signed evaluation is bounded above by its maximum over bit channels, attained by compactness.
\end{proof}

\clearpage
\paragraph{Two different thresholds.}
Beigi and Gohari \cite[Section 1.2]{BG} identify the answers to Problems 3 and 4. For binary input the two minima differ if Problem 4 uses finite convex combinations. The table gives the thresholds for ordinary memories, allowing all finite observation alphabets.
\begin{center}
\begin{tabular}{@{}lc@{}}
\toprule
Requirement on the dimension $d$ & Least $d$\\
\midrule
Optimize every paired score (Problem 3) & $2$\\
Stabilize $\conv\Gamma_d$ exactly (Problem 4) & $\infty$\\
Stabilize the pointwise or uniformly closed hulls & $2$\\
\bottomrule
\end{tabular}
\end{center}
Proposition~\ref{prop:binary} gives both upper bounds of two. To see sharpness, take a fair binary input, $Y=X$ and constant $Z$. A bit scores $\log 2$ while a one-dimensional memory scores zero. Equivalently, $\Gamma_1$ contains only the zero curve. Proposition~\ref{prop:finite} in Appendix~\ref{app:finite} shows that each finite hull is strictly contained in the next. Thus the thresholds agree after closure. With free flags the closed families coincide already at block size one, since classical memories include a bit.

The distinction is the order of the quantifiers. On any finite set of priors, Carathéodory's theorem gives an exact finite bit mixture, which may depend on that set. Exact membership requires one finite mixture for every prior. The approximation argument in \cite[Section 5]{BG} cannot by itself give this stronger conclusion. In particular, Proposition~\ref{prop:finite} at $k=1$ gives a qubit curve that no finite classical output alphabet can reproduce on the whole interval. The classical representation in \cite[Theorem 4(1) and Appendix E]{BG} allows a continuous mixing parameter, consistent with this obstruction.

\section{Identical contraction coefficients at every dimension}\label{sec:coefficient}

For a positive semidefinite matrix function $A(X)$ of size $d$ put
\[
 \mathcal E(A)=\E\Psi(A)-\Psi(\E A),\qquad T_OA=\E[A\mid O],\qquad
 \eta_d(X;O)=\sup_{\mathcal E(A)>0}\frac{\mathcal E(T_OA)}{\mathcal E(A)} .
\]
This is the coefficient of Wang and Gohari \cite[Definition 7]{WG} for $\Phi(t)=t\log t$. Their trace normalization cancels. Varying traces are allowed. For states, the fraction is $I(F;O)/I(F;X)$. A zero denominator gives zero output entropy by convexity. Polyanskiy and Wu \cite[Proposition 15]{PW} relate the channel-wide KL coefficient to comparison with an erasure channel. Hirche and Shaya \cite[Remark III.3]{HS} give two binary-input symmetric-output channels with the same KL coefficient. They report a sign change in the second derivative of the difference of their mutual information curves. We infer that neither channel is less noisy than the other. Indeed, applying a less-noisy order to a binary mixture of two input laws forces the corresponding difference of curves to be concave. Here we compare the entire sequences of matrix coefficients at one prior.

\begin{corollary}[Equal individual coefficients]\label{cor:equal}
For every full-support prior on $|\X|\ge4$ letters and every $\epsilon>0$ there exists $c\in(0,1)$ such that for each $k\ge1$ a strictly positive observation pair satisfies \eqref{eq:local} with tolerance $\epsilon$, \eqref{eq:win} with some positive gap, and
\begin{equation}\label{eq:equal}
 \eta_d(X;Y')=\eta_d(X;Z')=c\qquad(d\ge1).
\end{equation}
\end{corollary}
\begin{proof}
Put $U=\mathbf 1_{\{X=4\}}$. Choose a strictly positive informative binary observation $C$ of $U$ with posteriors on $\X$ within $\epsilon$ of $p$, for instance a binary symmetric channel sufficiently close to a fair coin. Write $c_0=\eta_1(U;C)>0$.

For any full-support binary input law, $\eta_d(U;C)=\eta_1(U;C)$. Indeed write the two PSD values as $M\pm H$. For the sign label $s=\pm1$ of the input, both entropies are Jensen differences of $\Psi(M+tH)$, using $t=s$ or $t=\E[s\mid C]$. Lemma~\ref{lem:line} writes both differences as integrals with the same measure of the corresponding scalar differences for the functions $1+sx$. Affine terms cancel. The line measure has mass $\Tr M$ and need not have mean zero. The scalar input values are nonnegative. A zero input gap gives a zero output gap, so the scalar bound applies under the integral without dividing by either gap. Scalar tests times the identity give the reverse bound.

Take $0<s_0<c_0$ and use Theorem~\ref{thm:main} at tolerance less than $\min(\epsilon,s_0p_*)$, using letters $1,2,3$ in the directions. Each original arm $O=Y,Z$ is independent of $U$ since every posterior keeps its fourth coordinate unchanged, including the reflected atom. Also $W_O(o\given x)\ge(1-s_0)p_o$. Within either class of $U$ the residual kernel $(W_O(o\given x)-(1-s_0)p_o)/s_0$ is stochastic with the same output law $p_o$. Thus with probability $1-s_0$ we may draw independently from $p_o$ and otherwise use the residual kernel. Revealing the independent branch label and applying Jensen bounds the within-class output entropy by $s_0$ times the within-class input entropy.

Write $\mathcal E(A\mid U)$ for the average of these within-class input entropies. By independence of $O$ and $U$, the output family is a mixture with fixed weights of the within-class output families on the same output law. Convexity of the entropy functional in the family therefore gives
\[
 \mathcal E(T_OA)\le s_0\mathcal E(A\mid U),\qquad
 \mathcal E(T_CA)\le c_0\mathcal E(\E[A\mid U]).
\]
The convexity follows by writing $\mathcal E$ as the average relative entropy to the mean and using joint convexity, with singular cases obtained by positive regularization.

For each arm use a fair independent switch to show either $O$ or $C$, including the switch in the output. The two contributions average, and $\mathcal E(A)=\mathcal E(A\mid U)+\mathcal E(\E[A\mid U])$. Thus the coefficient is at most $c_0/2$. Tests depending only on $U$ approach this value, so $c=c_0/2$ works at every size. Positivity and locality are preserved. The common branch cancels in the paired score, leaving exactly $\Delta(R)/2$ for every encoder.
\end{proof}

Thus the two lists do not detect the first block size permitting a positive score. Two copies of $Y'$ have the same lists and identically zero score. Whether one can do this on three letters remains open here, as does the distinct single-channel question of \cite[Remark 4]{WG} for the matrix subadditivity class.

\section{A qutrit advantage over qubits with classical flags}\label{sec:qutrit}

Can one see the second step of the hierarchy at an accuracy of a thousandth of a nat? The extended construction of Section~\ref{sec:scale} gives an unrestricted optimum below $10^{-10041}$ at this step. We give a different pair for which even a qubit supplemented by an arbitrary finite classical memory falls short by more than $0.0018$ nats. The input remains uniform on three letters.

\clearpage
\subsection{Channels and witness}
Use each distinct permutation of each posterior in the table, splitting the indicated mass equally. All decimal parameters are rational numbers given exactly.
\begin{center}
\begin{tabular}{@{}clcc@{}}
\toprule
Channel & Posterior seed & Orbit mass & Orbit size\\
\midrule
$Y$ & $(14,1,1)/16$ & $0.5246$ & 3\\
    & $(1,0,0)$     & $0.2672$ & 3\\
    & $(1,1,0)/2$   & $0.2082$ & 3\\
$Z$ & $(13,1,0)/14$ & $0.8508$ & 6\\
    & $(1,1,1)/3$   & $0.1492$ & 1\\
\bottomrule
\end{tabular}
\end{center}
Write $w_q$ for the individual output mass with positive sign for $Y$ and negative sign for $Z$. Each orbit has mean $p=(1,1,1)/3$. With $q^\epsilon=(1-\epsilon)q+\epsilon p$, the transition probability from $i$ to this output is $3|w_q|q_i^\epsilon$. Write $\Delta_\epsilon$ for the resulting score.

\begin{theorem}[Nine and seven outputs, computer-assisted]\label{thm:qutrit}
For every $0\le\epsilon<1$ the maximum of $\Delta_\epsilon$ over \eqref{eq:flags} with $k=2$ is zero. Equality holds exactly when the three conditional memory states coincide. At $\epsilon=10^{-6}$ the channels are strictly positive and the ordinary qutrit states
\begin{equation}\label{eq:three}
 R_i^{(3)}=\begin{pmatrix}
 2/5 & \sqrt{21/100}\,u_i^T\\
 \sqrt{21/100}\,u_i & 3I_2/40+(9/20)u_i u_i^T
 \end{pmatrix},\qquad
 u_i=\begin{pmatrix}\cos(2\pi i/3)\\ \sin(2\pi i/3)\end{pmatrix}
\end{equation}
satisfy
\[
 0.001805934034959950<\Delta_\epsilon(R^{(3)})<0.001805934034959951.
\]
\end{theorem}

For every curve in the pointwise closure of $\F_2$, at least one of the sixteen smoothed posteriors has directed error exceeding $0.000902967$ nats in the sense of Corollary~\ref{cor:hull}. The posterior may depend on the curve. This follows by applying \eqref{eq:test} to the stated gap. No claim of optimality for the qutrit is needed.

\begin{proof}
Along the first coordinate and $u_i$, the matrix in \eqref{eq:three} has determinant zero and trace $37/40$. The perpendicular eigenvalue is $3/40$. These are states. Trine inner products give rational coefficients for the characteristic polynomial of each posterior average. Section~\ref{sup:witness} derives the polynomial and encloses the score by rational root and logarithm bounds.

For the upper bound consider one flag value, with PSD matrices $A_i=t_i R_i$ of size two, padding smaller blocks with zeros. Here $t_i=\Tr A_i$ and $R_i$ is a state chosen arbitrarily when $t_i=0$. Define
\begin{equation}\label{eq:negative}
 \mathcal B(A)=-\sum_q w_q\Psi\Big(\sum_i q_i A_i\Big).
\end{equation}
By \eqref{eq:block} the unsmoothed score is the sum of $-\mathcal B(A)$ over flag values. Conversely, a block with $\mathcal B(A)<0$ would suffice for a violation. Take the direct sum over all six permutations of its input labels and divide by $2\sum_i t_i$, the common total trace. The sign is preserved by symmetry and homogeneity, since $\sum_q w_q q=0$.

We prove $\mathcal B(A)\ge0$ with equality precisely for $A_1=A_2=A_3$. This also suffices after smoothing, since the smoothed test equals the unsmoothed test on
\[
 A_i^\epsilon=(1-\epsilon)A_i+\epsilon(A_1+A_2+A_3)/3 .
\]
These are admissible blocks, and pairwise differences are multiplied by $1-\epsilon$.

For a nonzero block, scale and permute the traces to $t=(x^2,y^2,1)$, $0\le x\le y\le1$. Write $v_i$ for the Bloch vectors of $R_i$. For an edge opposite $i$ put $c_i=\norm{v_j-v_k}^2$, where $\{i,j,k\}=\{1,2,3\}$, and put $d_i=1-\norm{v_i}^2$. At each output let $T=q\cdot t$ and $r_i=q_it_i/T$, omitting zero-trace terms. The squared Bloch radius of the normalized output state is $1-D(r)$, where
\begin{equation}\label{eq:affineD}
 D(r)=\sum_i r_i d_i+\sum_i r_jr_k c_i
     =1-\Big\|\sum_i r_i v_i\Big\|^2 .
\end{equation}
Let $H(z)$ be the entropy of $(1\pm\sqrt{1-z})/2$. Thus
\begin{equation}\label{eq:splitB}
 \mathcal B=\mathcal B_0+\mathcal A,\qquad
 \mathcal B_0=-\sum_q w_q T\log T,\qquad
 \mathcal A=\sum_q w_q T H(D(r)).
\end{equation}
The trace term carries the information in the flag. The conditional prior $r$ also changes with the traces. Applying an ordinary-qubit bound separately to normalized states would miss both effects.

Three steps extend the finite inequalities to \emph{all} blocks.
\begin{enumerate}
\item Section~\ref{sup:scale} writes \eqref{eq:splitB} as an average over normalized coefficients $d_i,c_i$. The identity \eqref{eq:affineD} holds even for signed affine weights. Testing such weights gives linear constraints that exclude impossible configurations of nearly coincident vectors.
\item Away from equal traces, Section~\ref{sup:trace} bounds the interpolation error of $\mathcal B$ at fixed physical states. The verified lower bounds at trace corners strictly dominate the actual error. Near equal traces the required margin can vanish. There we prove $\mathcal B_0\ge0$ and $\mathcal A\ge0$ separately, using an analytic estimate in the region containing the constant states. Equality forces all traces and states to agree.
\item At each required trace corner the entropy arguments are affine in six variables. Section~\ref{sup:boxes} bounds the signed curvature on whole boxes and specifies the exhaustive subdivision. Section~\ref{sup:integer} gives the directed rounding bounds. All 1,691 trace tests pass, and the rational coverage check accounts for the full trace domain.
\end{enumerate}
This proves the block inequality and its equality case. Summing over the finitely many blocks completes the proof.
\end{proof}

\subsection{A penalty that fails with input-dependent flags}\label{sec:penalty}

The distinction between constant and varying traces can be quantified. Put
\[
 \mathcal J(A)=\tfrac13\sum_i\Psi(A_i)-\Psi\big((A_1+A_2+A_3)/3\big).
\]
The sum of $\mathcal J$ over the blocks is $I(F;X)$.

\begin{proposition}[Unsmoothed comparison, computer-assisted]\label{prop:penalty}
For the pair in Theorem~\ref{thm:qutrit} at $\epsilon=0$, every ordinary qubit and every mixture of qubits selected by an input-independent flag satisfies
\[
 \Delta_0(R)\le-10^{-4}I(F;X).
\]
There is an input-dependent flagged qubit with $I(F;X)>0$ and
\[
 -0.000059498096<\Delta_0(R)/I(F;X)<-0.000059498095 .
\]
\end{proposition}
\begin{proof}
For trace-one blocks add $10^{-4}$ to the mass of the vertex orbit of $Y$ and to the mass of the uniform orbit of $Z$. This adds $10^{-4}I(F;X)$ to the signed score. Section~\ref{sup:ordinary} proves its nonpositivity. Homogeneity and addition cover input-independent flags.

For the other direction take $t=(435,4700,4865)/10000$ and planar Bloch vectors
\[
 v(0),\quad 0.878\,v(47/40),\quad v(-59/40),\qquad
 v(a)=\frac{(1-a^2,2a)}{1+a^2}.
\]
The ratio $-\mathcal B(A)/\mathcal J(A)$ lies in the displayed interval by the two-eigenvalue calculation in Section~\ref{sup:ordinary}. Permutation and direct sum as in the preceding proof preserve the ratio.
\end{proof}
For positive smoothing the ordinary penalty applies to the information of the pre-averaged encoder. Theorem~\ref{thm:qutrit} gives the sign for unrestricted flags. The counterexample concerns the particular unsmoothed coefficient $10^{-4}$.

\section{Discussion}
A binary prior varies along one line. There a bit optimizes every finite linear test, although matching entire curves by finite mixtures is more restrictive. The two-dimensional simplex of ternary priors already permits a finite separating test that survives unlimited finite classical storage.

The explicit pairs show that the first two steps can both be detected at errors of order $10^{-3}$ nats. The second pair also illustrates a limitation of replacing a block by its normalized states. The sign of the optimum survives arbitrary classical flags, but a quantitative penalty for ordinary qubits fails on a block with unequal traces.

\paragraph{What remains open.}
Our observation alphabets grow with $k$. We have no exact upper bound in terms of all three alphabet sizes and no example of a single fixed law requiring unbounded dimension. Channel orders may quantify over all inputs and references \cite{HRF}. In particular, Hirche \cite[Theorem 3.2]{Hirche} shows that reference dimension $d_B^2$ suffices to obtain a signed lift from the Hermitian-smoothed $\chi^2$ comparison, where $d_B$ is the dimension of the target output. That test has different hypotheses from optimization of $\Delta$ at a fixed prior.

\paragraph{The erasure restriction.}
If $Z$ reveals $X$ with probability $a$ and otherwise reports an erasure, then $\Delta=I(F;Y)-aI(F;X)$. Theorem~\ref{thm:main} does not impose this restriction. A strict increase $\eta_{d'}(X;Y)>\eta_d(X;Y)$ for $d'>d$ in the logarithmic coefficient of Section~\ref{sec:coefficient} would give a separation with this restriction for flagged blocks. Indeed take $a=\eta_d(X;Y)\in[0,1]$, where the upper bound follows by Jensen. By \eqref{eq:block} a block $A$ contributes $\mathcal E(T_Y A)-a\mathcal E(A)$. This is nonpositive for every block of size at most $d$, but positive for some PSD family $A_x$ of size $d'$. To embed this family into density matrices, set
\[
 R_x=tA_x\oplus(1-t\Tr A_x)
\]
for sufficiently small $t>0$. The first block's contribution scales by $t$ because the linear trace terms cancel. The scalar block contributes $O(t^2)$ by Taylor expansion of $u\log u$ at one. The total is therefore positive. The paired separations proved here leave the single-coefficient question open.

\appendix
\section{Explicit ternary examples}\label{app:qubit}

\subsection{An analytic certificate and a perturbation bound}
Here is a small example of the first separation, independent of the very small general lower bounds. It uses nine and sixteen outputs. The classical bound holds for every finite alphabet of the auxiliary variable.

Take $X$ uniform on three letters. Let $v_i$ be the three unit vectors in the plane at angles $0,2\pi/3,4\pi/3$ and $e_l$ the four axes at angles $\pi/24+l\pi/4$ for $0\le l<4$. Put
\[
 W_t(l,\sigma\given i)=\frac{1+2\sigma t\langle v_i,e_l\rangle}{8},
 \qquad \sigma=\pm1.
\]
Use the exact values
\[
 a=0.263,\qquad b=0.443,\qquad c=0.504,\qquad
 w=0.663,\qquad q=0.3302384 .
\]
For $Y$ use $W_b$ with probability $w$ and otherwise a single erasure. For $Z$ use $W_a$ and $W_c$ on disjoint output alphabets with probabilities $1-q,q$. All rows sum to one. The angle between a trine line and any of the four axes is at least $\pi/24$ modulo reflections, and $2c\cos(\pi/24)<1$, so all entries are positive.

\paragraph{Qubit score.}
Use $R_i=(I+v_{i1}\sigma_x+v_{i2}\sigma_z)/2$ with the Pauli matrices $\sigma_x,\sigma_z$. These are pure states with mean $I/2$. Since $\sum_i v_iv_i^T=3I/2$, a non-erasure posterior has Bloch vector $\sigma t e_l$. Define
\[
 b_0(t)=\frac{(1+t)\log(1+t)+(1-t)\log(1-t)}2 .
\]
The score satisfies
\begin{equation}\label{eq:qubit}
 5.13243730554\cdot10^{-6}<w b_0(b)-(1-q)b_0(a)-q b_0(c)
 <5.13243730555\cdot10^{-6}.
\end{equation}
For a rational check sum $t^{2j}/(2j(2j-1))$ for $1\le j\le32$. The error is between zero and $t^{66}/(66\cdot65(1-t^2))$.

\paragraph{Classical score.}
For a posterior $p'$ of $X$ given one value of a classical memory, put $z=2\sum_i p'_i v_i$ and $r=\norm z^2\le4$. On a branch of strength $t$, the output divergence from its marginal is the four-axis average of $b_0(t\langle z,e_l\rangle)$, by pairing the two signs. Each argument has modulus below one since $z$ belongs to the convex hull of the three $2v_i$. This step uses the triangle, since the enclosing disk alone would allow $2c>1$.

For $r>0$ let $M_j$ be the four-axis average of the $2j$-th powers of the cosines relative to $z$. Expanding these powers, only harmonics divisible by eight survive, giving
\[
 M_1=\tfrac12,\quad M_2=\tfrac38,\quad M_3=\tfrac5{16},\quad
 M_4=\frac{35+\cos(8\theta)}{128}\ge\tfrac{17}{64},
\]
where $\theta$ is the angle from the first axis. Cauchy--Schwarz gives $M_{j+1}M_{j-1}\ge M_j^2$. Use $L_j=M_j$ for $j\le3$ and $L_j=(17/64)(17/20)^{j-4}$ for $j\ge4$. Then $M_j\ge L_j$. Set
\[
 d_j=\frac{(1-q)a^{2j}+qc^{2j}-wb^{2j}}{2j(2j-1)},\qquad
 P(r)=\sum_{j=1}^{18}d_jL_jr^{j-1}.
\]
The first three signs are $+,-,+$. All later terms are positive since $qc^8>wb^8$ and $c>b$. The one negative term uses an exact moment. The difference of conditional divergences in the order $Z-Y$ is therefore at least $rP(r)$. The case $r=0$ gives zero for both.

All nonlinear coefficients of $P$ are positive. For $r_0=327/250$, direct rational substitution gives
\[
 \min_{s\in\{0,4\}}\big(P(r_0)+(s-r_0)P'(r_0)\big)>5.1287\cdot10^{-8}.
\]
By convexity this bounds $P$ from below on $[0,4]$. For the uniform prior $u$, the trine inner products give $D(p'\Vert u)\le\chi^2(p',u)=r/2$. Averaging over memory values proves
\[
 \Delta(R)\le-1.0257\cdot10^{-7}I(F;X)
 \qquad\text{for every classical memory }F .
\]

\paragraph{An explicit six-letter variant.}
The branch of strength $t$ has uniform output marginal and transition probabilities at least $(1-2t)/8$. The independent-branch bound of Section~\ref{sec:coefficient} and the trivial bound one give $\eta_d(X;W_t)\le\min(2t,1)$. The branch label is independent of $X$ and included in the output, so the output entropy functional is the weighted sum over branches. Hence
\[
 \eta_d(X;Y)\le 2wb,\qquad
 \eta_d(X;Z)\le 2(1-q)a+q,\qquad
 \max\{2wb,2(1-q)a+q\}<25/36.
\]
Append a fair independent sign $U$ to the input and a common noisy sign $B$ with $\Pr(B=b\mid U=u)=(1+5bu/6)/2$ to each output. The coefficient of the sign channel is $(5/6)^2$ at all sizes. Indeed the binary reduction above gives the scalar case, where $b_0((5/6)t)\le(5/6)^2b_0(t)$ by the positive even series, with the ratio tending to $(5/6)^2$ at zero. Fixed-size tensorization \cite[Example 1 and Theorem 16(ii)]{WG} takes the maximum of the two factors. Conditioning on $B$ averages any joint encoder over $U$ without changing the prior of $X$ or increasing the block size. The chain rule cancels $I(F;B)$, so the smaller-memory inequality survives and the winning encoder can ignore $U$. This gives strictly positive channels with $18$ and $32$ outputs, both coefficients exactly $25/36$ at every size, classical maximum zero and the unchanged qubit score \eqref{eq:qubit}. The posteriors in this example have fixed displacements from the prior.

\paragraph{Perturbation of the channels.}
Let $e=5\cdot10^{-8}$. For each original channel $W$ allow any stochastic $W'$ satisfying $(1-e)W\le W'\le W/(1-e)$ entrywise. Each channel is a mixture of weight $1-e$ of the other and weight $e$ of a residual channel. Revealing the independent mixture label and applying data processing gives
$|I(F;W')-I(F;W)|\le eI(F;X)$, writing $W$ for its output. The classical score remains at most $-2.57\cdot10^{-9}I(F;X)$. For the qubit witness $I(F;X)=\log2$, so \eqref{eq:qubit} leaves a score above $5.0631\cdot10^{-6}$ nats. These bounds certify a separation without identifying the best qubit encoding.

\subsection{A classical versus qubit comparison with nine and seven outputs}\label{sec:orbit}

The following alternative uses nine outputs for $Y$ and seven for $Z$. It gives a qubit score above $0.00124$ nats with strictly positive channels. Its classical bound uses a small finite subdivision check. The previous example has a shorter analytic certificate and an explicit perturbation margin.

This pair differs from that of Theorem~\ref{thm:qutrit} in both the posteriors and the masses. Again use the uniform ternary prior. Distribute each mass equally over the distinct permutations of its posterior.
\begin{center}
\begin{tabular}{@{}clcc@{}}
\toprule
Channel & Posterior & Mass & Orbit size\\
\midrule
$Y$ & $(13,1,1)/15$ & $0.5334$ & 3\\
    & $(1,0,0)$ & $0.2001$ & 3\\
    & $(1,1,0)/2$ & $0.2665$ & 3\\
$Z$ & $(9,1,0)/10$ & $0.8527$ & 6\\
    & $(1,1,1)/3$ & $0.1473$ & 1\\
\bottomrule
\end{tabular}
\end{center}
Each orbit has barycenter $p$. For positivity replace each posterior $q$ by $(1-\epsilon)q+\epsilon p$ with $\epsilon=10^{-8}$. Bayes inversion gives the channels. For the trine states the output Bloch radii are $4/5,1,1/2,\sqrt{73}/10,0$, respectively, before smoothing. They are all multiplied by $1-\epsilon$ afterwards. Thus the signed weighted sum of $b_0$ at the new radii lies in
$(0.001241664379258,0.001241664379259)$.

\paragraph{Classical certificate.}
It suffices to treat the unsmoothed comparison. Indeed the smoothed score on states $R_x$ is the unsmoothed score on $(1-\epsilon)R_x+\epsilon\sum p_i R_i$, which preserves classicality. For a classical memory outcome write $a_i=3\Pr(X=i\mid F=f)$ and order the entries so $a_1\ge a_2\ge a_3$. Write $\phi(t)=t\log t$ and let angle brackets denote averages over $i$ or over ordered pairs $i\ne j$. The likelihood ratio at an output with posterior $q$ is $q\cdot a$. Therefore the following inequality bounds the unsmoothed score by $-10^{-5}I(F;X)$ on averaging over memory outcomes.
\begin{align*}
 0.8527\left\langle\phi((9a_i+a_j)/10)\right\rangle
 &\ge 0.5334\left\langle\phi((4a_i+1)/5)\right\rangle\\
 &\quad+0.20011\langle\phi(a_i)\rangle
       +0.2665\left\langle\phi((3-a_i)/2)\right\rangle .
\end{align*}

The ordered domain is a triangle with vertices $(1,1,1)$, $(3/2,3/2,0)$ and $(3,0,0)$. Start there and apply the following tests in order.
\begin{enumerate}
\item If the triangle lies in $|a_i-1|\le0.01$, use the bounds $(t-1)^2/(2\cdot1.01)$ and $(t-1)^2/(2\cdot0.99)$ on $\phi(t)-(t-1)$. All linear averages vanish. The mean squared displacement on the left is $0.73$ times $\langle(a_i-1)^2\rangle$ before weighting, since $\langle(a_i-1)(a_j-1)\rangle=-\langle(a_i-1)^2\rangle/2$. The comparison follows from
\[
 \frac{0.8527\cdot0.73}{1.01}>
 \frac{0.5334\cdot0.64+0.20011+0.2665/4}{0.99}.
\]
\item Otherwise replace each left term $\phi(t)$ by its tangent $t\log r+t-r$ at the argument $r$ of the centroid. The linear corrections sum to zero. If this affine lower bound dominates the convex right side at the three vertices, it does so throughout.
\item If neither test certifies the triangle, join its edge midpoints and repeat on all four children.
\end{enumerate}
For clarity, the complete integer check uses bounds on $\log x$ obtained by reducing $x$ to $y\in[1,2]$ by powers of two. With $w=(y-1)/(y+1)$, sum $2w^{2j+1}/(2j+1)$ for $0\le j<27$, flooring each term in units of $10^{-22}$. Add 28 units for an upper bound, since the geometric tail starting at exponent 55 is less than one unit. Use the same bounds for $\log 2$, reversing them for negative multipliers. At zero use $\phi(0)=0$ directly. Using lower bounds on the left and upper bounds on the right gives 10 leaves of the first kind and 1461 of the second, with maximum depth 10 from depth zero. For the qubit score, bracket $\sqrt{73}/10$ by adjacent multiples of $10^{-22}$ and use monotonicity of $b_0$. The accompanying script \texttt{orbit\_certificate.py} implements these checks.

\section{Binary inputs and finite mixtures}\label{app:finite}

Here we distinguish the usual algebraic convex hull, consisting of finite convex combinations, from its closure. Throughout the paper flags have finitely many values.

\begin{proposition}\label{prop:finite}
On every alphabet of size at least two, for each $k\ge1$ some curve in $\Gamma_{k+1}$ lies outside $\F_k$. In particular $\conv\Gamma_k\subsetneq\conv\Gamma_{k+1}$ even on two letters.
\end{proposition}
\begin{proof}
It suffices to use two letters, since one can duplicate a state and restrict priors to the original edge. Set $m=k+1$. We first reduce equality of curves to an identity between eigenvalue functions, then give a pair for which that identity is impossible.

\paragraph{What the curve determines.}
Write the states as $M\pm H$ as in Proposition~\ref{prop:binary}. The negative second derivative in $u$ is $\int x^2/(1+ux)\dd\mu(x)$. Its Taylor coefficients determine every moment of $x^2\mu$, and hence that measure by polynomial density on $[-1,1]$. In particular the curve determines
\[
 F(z)=\Tr(H-zM)_+=\int_{x>z}(x-z)x^{-2}\dd(x^2\mu)(x)
 \quad(z>0).
\]
For a flagged encoding this trace is the sum over its blocks, including any input-dependent weights. If the same curve were realized in $\F_k$, $F$ would be a finite sum of positive-part traces of Hermitian pencils of size at most $k$.

\paragraph{A pencil whose eigenvalue branches admit all permutations.}
Let $d_j=j-(m+1)/2$ for $1\le j\le m$, $D_*=\diag(d_j)$,
$v=(1,\epsilon,\ldots,\epsilon)^T$ and $A=I+vv^*$. Take $\epsilon>0$ sufficiently small, and set
\[
 M=A/\Tr A,\qquad H=\delta D_*/\Tr A,\qquad 0<\delta<1/m.
\]
These choices give positive definite states of trace one. For $z\ne0$, an eigenvalue of $H-zM$ has the form $(\delta w-z)/\Tr A$ where the rank-one determinant identity gives
\[
 f(w)=\frac1{w-d_1}+\epsilon^2\sum_{j=2}^{m}\frac1{w-d_j}
       =-\frac{\delta}{z}.
\]
None of the poles is a solution after clearing denominators, since every residue is positive. Here $w$ parametrizes the eigenvalues of $D_*-(z/\delta)vv^*$, so continuation in $z$ permutes the eigenvalues exactly as it permutes the inverse branches of $f$. We show that continuation around complex loops in $z$ induces the full symmetric group $S_m$ on the $m$ branches.

For each $j>1$ put $a_j=d_j-d_1$ and $w=d_j+\epsilon y$. The critical point equation $f'(w)=0$ becomes
\[
 -\frac1{(a_j+\epsilon y)^2}-\frac1{y^2}
 -\epsilon^2\sum_{\substack{l>1\\l\ne j}}\frac1{(d_j-d_l+\epsilon y)^2}=0.
\]
The two limiting solutions $y=\pm i a_j$ are simple. By the implicit function theorem each persists with an $O(\epsilon)$ displacement, giving critical values
\[
 a_j^{-1}\mp 2i\epsilon/a_j+O(\epsilon^2).
\]
These values are all distinct for small positive $\epsilon$. After clearing squared denominators, the numerator of $f'$ has leading term $-(1+(m-1)\epsilon^2)w^{2m-2}$. We have therefore accounted for all its zeros. The poles are simple and $f$ has a simple zero at infinity, so there are no further branch points.

After removing the critical values and their preimages, this rational map is a covering of punctured spheres. The source remains path connected, so the permutations act transitively. Loops around individual critical values generate the action, and each exchanges exactly two sheets by the local square-root form at a simple critical point. Transpositions generating a transitive action generate $S_m$, since their edge graph is connected. The change of variable $-\delta/z$ preserves this property.

\paragraph{Why a sum of smaller tails is impossible.}
For real $z>0$ the spectrum is simple, as $f'$ is strictly negative at every real solution. Since $M>0$, the ordered eigenvalues of $H-zM$ are strictly decreasing in $z$. The largest starts positive and eventually becomes negative. Just before its zero it is the only positive eigenvalue, so $F$ is one eigenvalue branch there.

Suppose the proposed finite sum of smaller traces exists. On a subinterval each is a sum of analytic eigenvalue branches counted with multiplicity. To see this, take the distinct roots of each characteristic polynomial over $\mathbb C(z)$, excluding the finitely many exceptional points where the square-free part has a pole or a multiple root, and the zeros of branches that are not identically zero. Choose a base point there. The trace identity gives an identity of analytic germs. All branches can be continued along loops avoiding a common finite exceptional set. Removing extra points does not diminish the permutations of the target branches, since loops may be perturbed to avoid finitely many points.

Let $G$ be the finite group of simultaneous permutations so obtained. It acts linearly on the complex span of all the germs, since analytic continuation preserves linear relations. The subspace $U$ spanned by differences of target branches is a nontrivial irreducible representation of dimension $m-1$. Indeed it is a nonzero image of the zero-sum subspace of $\mathbb C^m$ under the map sending basis vectors to target germs. That subspace is irreducible under $S_m$ since subtracting the image of a nonzero vector under a suitable transposition gives a nonzero multiple of a coordinate difference, whose permutations span it.

Average an inner product over $G$ and project equivariantly onto $U$. The orbit of any smaller pencil branch has size $r\le k$. Its orbit sum is invariant and projects to zero. Thus the projection of its orbit span has dimension at most $r-1<m-1$, so by irreducibility it vanishes. This argument makes no independence assumption on the competing orbits. The identity for $F$ now forces one target branch to project to zero. By transitivity they all do, contradicting the definition of $U$.
\end{proof}

On two letters, Proposition~\ref{prop:binary} nevertheless puts each of these witnesses in the uniform closure of classical bit mixtures. In fact any fixed finite list of values can be matched exactly by a finite bit mixture by compactness and Carathéodory's theorem in the finite evaluation space. Passing from all such finite lists to one finite mixture valid on the entire simplex would change the quantifiers.

\clearpage
\section*{Proofs and computational materials}
The supplement gives the finite inequalities for Section~\ref{sec:qutrit}. The ancillary directory \texttt{checks/} contains the integer checkers, input tables and replay instructions. The proof of Theorem~\ref{thm:main} is independent of these computations.

A separate Lean formalization gives an alternative construction for \eqref{eq:local}--\eqref{eq:win} with $6(2m+3)(2m+1)$ outputs per arm and a different positive gap. It includes the finite test against the pointwise closure of the flagged family. The sharper bounds in the table of Theorem~\ref{thm:main}, the rate in Corollary~\ref{cor:rates}, the explicit examples, the binary finite-mixture argument and the equal-coefficient result are outside that formal theorem.

\section*{Use of AI tools}
OpenAI's ChatGPT and Codex assisted with mathematical development, literature searches, proof reconstruction, writing and revision, numerical verification, computer-assisted proofs and Lean formalization. Anthropic's Claude Opus was used to review the manuscript and suggest improvements. The author takes full responsibility for the contents of this paper.

\clearpage
\renewcommand{\thesection}{S\arabic{section}}
\renewcommand{\theHsection}{supp.\arabic{section}}
\setcounter{section}{0}
\renewcommand{\theequation}{S\arabic{equation}}
\renewcommand{\theHequation}{supp.\arabic{equation}}
\setcounter{equation}{0}
\pdfbookmark[0]{Supplement to the qutrit theorem}{suppintro}
\markboth{Supplement}{Supplement}
\fancyhead[L]{\small\sffamily\color{ink}Supplement \enspace$\cdot$\enspace Qutrits and flagged qubits}
\begin{center}
{\LARGE\bfseries\color{ink}Supplement to Section~\ref{sec:qutrit}\par}
\smallskip
{\large A finite certificate for the second dimension step\par}
\end{center}

We use the channel table and notation of Theorem~\ref{thm:qutrit}. The challenge is to rule out a positive score for a continuum of triples of subnormalized matrices. There are two sources of degeneracy. The normalized states can approach a common pure state, and the traces can approach equality. We remove a common entropy scale in Section~\ref{sup:scale} and treat the nearly equal traces separately in Section~\ref{sup:trace}. Sections~\ref{sup:boxes} and~\ref{sup:integer} specify what is certified at each trace vertex. Sections~\ref{sup:witness} and~\ref{sup:ordinary} give the witness calculation and the separate ordinary-qubit estimate.

The directory \texttt{checks/} accompanies the paper. From there, \texttt{sh replay.sh} recomputes all finite inequalities used here with Python~3.10 or later and a C++17 compiler supporting OpenMP and signed 128-bit integers. Keep assertions enabled. No optimizer output is used in an acceptance decision.

\section{Normalizing three Bloch vectors}\label{sup:scale}

\subsection{An entropy identity}
Some upper bounds on the set of physical triples allow arguments above one in \eqref{eq:affineD}. Extend the entropy to $z\ge0$ by
\[
 H(z)=\frac14\int_0^\infty\frac{\log(1+z/y)}{\sqrt{1+y}}\dd y .
\]
At zero the integral vanishes continuously. Its derivative for $z>0$ is
$\tfrac12\int_1^\infty(v^2+z-1)^{-1}\dd v$ by $v=\sqrt{1+y}$. This agrees on $(0,1)$ with the derivative of the binary entropy in \eqref{eq:splitB}. In particular $H'>0$. Differentiating the first integral twice gives
\[
 K(z)=-H''(z)=\frac14\int_0^\infty\frac{\dd y}{(y+z)^2\sqrt{1+y}}\le\frac1{4z},
\]
a positive decreasing function. Symbols $K$ and $H$ in this supplement refer only to these scalar functions.

For $0<s\le1$ define a probability law on $[0,\infty)$ by
\[
 \dd\nu_s(a)=s\delta_0(\dd a)+\frac{s(1-s)}{2(1+sa)^{3/2}}\dd a .
\]
For all $z\ge0$,
\begin{equation}\label{eq:scaling}
 H(sz)-H(s)=\int\left[H\left(\frac{z+a}{1+a}\right)-H(1)\right]\dd\nu_s(a).
\end{equation}
Indeed in the difference of integrals on the right change variables from $u$ to $y=a+(1+a)u$. The logarithm becomes $\log((y+z)/(y+1))$, of constant sign. Interchange integrals and use
\[
 \int_{[0,y]}\frac{\dd\nu_s(a)}{\sqrt{1+a}}
 =s\sqrt{\frac{1+y}{1+sy}},
\]
as follows by differentiation and the atom at zero. Substitution of $sy$ for the new integration variable gives the left side.

\subsection{A finite set of affine tests}
Let $\mathcal P$ consist of the following triples, each divided by its coordinate sum.
\begin{itemize}
\item All permutations of $(0,1,1),(1,1,1)$ and $(1,k,k)$ for $k=2,3,4,6$.
\item Integer triples of sum $12$ with entries in $[-6,18]$ for which all entries are nonnegative, at least one is zero, or all three are divisible by three.
\end{itemize}
Put $s=\max_{r\in\mathcal P}D(r)$. Every test lies in the affine plane $\sum r_i=1$, so \eqref{eq:affineD} gives $D(r)\le1$. The vertices and edge midpoints belong to $\mathcal P$, whence $s\ge0$, with $s=0$ only if all $d_i,c_i$ vanish. In that case $\mathcal B=\mathcal B_0$.

For $s>0$ replace the six coefficients by
\begin{equation}\label{eq:shape}
 d_i^*=\frac{d_i/s+a}{1+a},\qquad c_i^*=\frac{c_i}{s(1+a)}.
\end{equation}
Then $D^*(r)=(D(r)/s+a)/(1+a)$ for every affine weight. Apply \eqref{eq:scaling} at $z=D(r)/s$ for each \emph{output} weight, which is a probability vector. Since $\sum_q w_qT=0$, the terms constant in $r$ cancel. Hence $\mathcal A$ and $\mathcal B$ are averages of their transformed values under $\nu_s$. This transformation is independent of the traces.

Every transformed sextuple satisfies
\begin{equation}\label{eq:poly}
 0\le d_i^*\le1,\quad 0\le c_i^*\le4,\quad
 c_i^*\le2(c_j^*+c_k^*),\quad \max_{r\in\mathcal P} D^*(r)=1 .
\end{equation}
Use the vertices, midpoints and squared triangle inequality. In addition, $c_i^*$ remain squared Euclidean distances. This last property is used in Section~\ref{sup:near} only. Drop the stars below. For probability vectors the relaxed arguments satisfy $0\le D\le1+4/3$, since $\sum r_jr_k\le1/3$.

Why include signed tests? The coefficients $d=(0,1,1)$, $c=0$ satisfy $D(r)\le1$ for \emph{every} probability vector. They would require three identical vectors with unequal lengths. At $t=(7/9,1,1)$, \eqref{eq:splitB} gives $\mathcal B<-0.00002830$ for these coefficients, by the eigenvalue bounds of \texttt{relaxation.py}. The affine test $r=(-1,2,3)/4$ gives $D(r)=5/4$ and excludes this point. In fact, put $G_{ii}=1-d_i$ and $G_{jk}=1-(d_j+d_k+c_i)/2$ for $j\ne k$. Then $1-D(r)=r^T G r$ on the affine plane. Testing all real affine weights would imply $G\succeq0$ by homogeneity and continuity on the sum-zero subspace. The finite list in \eqref{eq:poly} supplies only necessary conditions, which suffice for the proof.

\paragraph{A related planar reduction.}
For any two ternary posterior laws with a common mean, the sign of the block comparison for real symmetric qubits implies the same sign for complex qubits. Indeed the three Bloch vectors lie in an affine plane. For a unit normal $e$ write $v_i=\beta e+\sqrt{s}\,u_i$, where $s=1-\beta^2$ and $u_i$ lie in the perpendicular unit disk. If $s=0$, all states coincide and only the scalar test remains. Otherwise $D(r)=s(1-\norm{\sum r_i u_i}^2)$. By \eqref{eq:scaling}, the block score is an average of scores with the original traces and vectors $u_i/\sqrt{1+a}$. Their plane through the origin can be identified with the real Pauli plane. The same argument works for $\mathcal J$ and thus for a score with a fixed information penalty. The box proof below works directly with \eqref{eq:poly}.

\subsection{The trace term}\label{sup:scalar}
Write $\phi(t)=t\log t$ and $\bar t=\sum_i t_i/3$. We use the scalar certificate
\begin{equation}\label{eq:scalar2}
 \mathcal B_0\ge0.002\left(\tfrac13\sum_i\phi(t_i)-\phi(\bar t)\right).
\end{equation}
By homogeneity, normalize to $\bar t=1$ unless all traces vanish. Increase the vertex mass of $Y$ and uniform mass of $Z$ by $0.002$. The latter contributes zero. In decreasing order the traces lie in the triangle with vertices $(1,1,1),(3,0,0),(3/2,3/2,0)$. The three $Y$ arguments are $(13t_i+3)/16,t_i,(3-t_i)/2$, and the nonuniform $Z$ arguments are $(13t_i+t_j)/14$ for ordered pairs $i\ne j$.

Apply the subdivision in Appendix~\ref{sec:orbit} with the present arguments and masses. In the central region $|t_i-1|\le1/200$, Taylor expansion about one gives the desired comparison by
\[
 \frac{0.8508(157/196)}{1.005}>
 \frac{0.5246(169/256)+0.2692+0.2082/4}{0.995}.
\]
Away from that region use the tangents of the $Z$ sum at each triangle's centroid, comparing with the convex $Y$ sum at all three vertices. The same 27-term logarithm bounds as in Appendix~\ref{sec:orbit} give 10 central and 1,338 tangent leaves, maximum depth 11 (\texttt{qutrit\_classical.py}). Strict convexity gives $\mathcal B_0>0$ for unequal traces.

This estimate also applies with the same penalty to a block whose nonzero normalized states are collinear, including a block missing an input. Write $A_i=t_i(M+u_i H_0)$ with endpoint states $M\pm H_0$ and $|u_i|\le1$. The law in Lemma~\ref{lem:line} has mass one and mean zero. Up to an affine function of $q$, $\Psi(\sum q_i A_i)$ equals the integral of $\phi(\sum q_i t_i(1+u_i x))$ against that law. This follows by factoring out $T$, using \eqref{eq:line} and including $T\log T$. Both signed differences annihilate affine terms. Integrating \eqref{eq:scalar2} yields $\mathcal B\ge0.002\,\mathcal J$.

\section{From a trace grid to all traces}\label{sup:trace}

Put $R=2^{40}$ in the rest of the supplement as a fixed-point denominator. Write $M=8192$. The grid in $(x,y)$ uses multiples of $1/M$. We interpolate in the \emph{traces} $(x^2,y^2)$ with product weights. An exchanged corner on a diagonal cell is covered by simultaneous permutation of the input labels. All vertex bounds are uniform over the shapes under consideration.

\subsection{Cells away from equal traces}
For an interval $[l^2,(l+h)^2]$, the gap of linear interpolation above $\phi$ is at most
\[
 E(l,h)=h^2\min\{1,(2+h/l)^2/8\},
\]
using just the first term at $l=0$. Indeed, for a variable $U$ on the two endpoints with mean $m>0$, the inequality $\log z\le z-1$ gives
\[
 \E\phi(U)-\phi(m)\le\frac{\operatorname{Var} U}{m}
 =\frac{(m-l^2)((l+h)^2-m)}m\le h^2 .
\]
The last inequality follows by completing a square, and zero mean is immediate. For the second estimate bound $\phi''$ by $1/l^2$ and the variance by a quarter of the squared interval length. For $h>0$ the actual gap is strictly below $E(l,h)$. At an endpoint it vanishes. In the interior the logarithm inequality is strict at the larger endpoint, and the second derivative bound is strict away from the lower endpoint when $l>0$.

Fix three physical states. Write $G(f)$ for the average over the four corners minus the value at their barycenter, using the product weights just described. For each output,
\begin{equation}\label{eq:sandwich}
 G(\phi(T))\le G\Big(\Psi\Big(\sum_i q_i t_iR_i\Big)\Big)
 \le \sum_i q_i G(\phi(t_i)).
\end{equation}
The middle gap is the average relative entropy of the corner matrices to their mean. Taking traces gives the lower bound by data processing. For the upper bound start with $\bigoplus_i q_it_iR_i$ and discard the index $i$. Its gap is exactly the right-hand side. These data-processing inequalities hold for positive matrices of arbitrary trace by separating the scalar trace term from the relative entropy of the normalized matrices. Zero traces follow by continuity.

For a square of width $h$ in square roots with lower endpoints $l_1,l_2$, we claim
\begin{equation}\label{eq:cost}
 G(\mathcal B)<\sum_{i=1,2} B(l_i)E(l_i,h),\quad
 B(l)=\frac{1-0.2672-l^2(0.5246\cdot198/256+0.2082/2)}3 .
\end{equation}
The $Z$ sum in $\mathcal B$ contributes at most $\sum_iG(\phi(t_i))/3$ by \eqref{eq:sandwich}. The subtracted vertex terms of $Y$ save $0.2672/3$ times each scalar gap. For every other $Y$ term and varying coordinate $i$,
\[
 \partial_{t_i}^2\phi(T)=q_i^2/T\ge q_i^2 l_i^2/t_i
\]
when $T,t_i>0$, since $T\le1$. Use zero saving when $l_i=0$ or $q_i=0$. Thus $\phi(T)-\sum_{i=1,2} q_i^2 l_i^2\phi(t_i)$ is separately convex. Interpolate successively in each coordinate and use the lower bound in \eqref{eq:sandwich}. The two remaining orbits have sums of squared entries $198/256$ and $1/2$. This gives the coefficients in \eqref{eq:cost}, which are strictly positive. Strictness follows from the scalar bound.

For an ordinary record $(i,j,g)$ in \texttt{ordinary.jobs}, \texttt{check.cpp} proves $\mathcal B\ge g/R$ at $(i,j)/M$ for all normalized shapes in \eqref{eq:poly}. By \eqref{eq:scaling} this holds at the same corner for every physical triple. If $s=0$, the normalized shape $d_i=1,c_i=0$ gives the same $\mathcal B_0$ by cancellation. We first return to physical triples at the vertices and only then apply \eqref{eq:cost}. This order matters because \eqref{eq:sandwich} uses physical states.

The rational verifier \texttt{verify.py} starts with the unit square. It uses an ordinary cell when its smaller coordinate stays at or below $511/512$ and the four certified bounds each cover the right-hand side of \eqref{eq:cost}. It treats cells wholly in the upper square by the next argument. Otherwise it bisects both axes. It uses symmetry, verifies the full area by exact recursion on closed cells, and rejects missing required bounds. Thus $\mathcal B>0$ throughout every ordinary cell.

\subsection{The square near equal traces}\label{sup:near}
Now $511/512\le x,y\le1$, so $t_i\in[l,1]$ for $l=0.996$. The corner $t=(1,1,1)$ includes the constant encoders, precluding an absolute positive lower bound. Keep a fixed transformed sextuple from \eqref{eq:shape} throughout the square. We will prove $\mathcal A\ge0$ separately from \eqref{eq:scalar2}. Put $L=r\cdot d$ and $C=\sum_i r_jr_k c_i$.

\paragraph{All deficits at least $63/64$.}
Since $D(p)\le1$, we have $\sum c_i\le9/64$ and $0\le C\le9/256$. Put
\[
 \alpha=0.5246(13/16)^2+0.2672+0.2082/4,\qquad
 \beta=0.8508(157/196).
\]
For $\sum_i b_i=0$, symmetry gives
$\E_Y(q\cdot b)^2=\alpha\sum_i b_i^2/3$ and
$\E_Y q_j q_k=(1-\alpha)/9$ for $j\ne k$. Indeed each orbit has variance factor $(3\sum_i q_i^2-1)/2$. Use $\beta$ for $Z$.

Take $m=\sum_i t_i d_i/\sum_i t_i$ and $b_i=t_i(d_i-m)$. Expand $TH(L)$ about $m$. The constant and linear terms cancel and $T(L-m)^2=(q\cdot b)^2/T$. On $[63/64,1]$ the series in \eqref{eq:HK} gives
\[
 1/6\le K\le k_*:=1/6+1/320+1/(4\cdot64\cdot63)<1/4 .
\]
Indeed the terms beyond the linear one are bounded by a geometric series with coefficient $1/4$. The signed Taylor remainder is at least
$(\beta/6-\alpha k_*/l)\sum b_i^2/6\ge0$.
For the increments from $L$ to $L+C$, the bounds $H'(1)=1/2$ and $K\le1/4$ give $0.491\le H'\le0.504$ throughout $[63/64,1+9/256]$. Since $TC=\sum_i q_jq_k t_jt_k c_i/T$, the signed increment is at least
\[
 \frac{0.491(1-\alpha)-0.504(1-\beta)/l}{9}\sum_i t_jt_k c_i .
\]
The coefficient is strictly positive. The exact comparisons are in \texttt{verify.py}.

\paragraph{Some deficit below $63/64$.}
At all grid points of this square the records in \texttt{near.jobs} require $\mathcal A\ge19000/R$ for these shapes. We bound the interpolation cost for a square of width $1/M$. First differentiate along an affine line in $r$ with velocity $r_i'=r_i b_i$, $\sum r_i b_i=0$. Write $V=\sum r_i b_i^2$ and $z=L+C$. Then
\begin{align*}
 |L'|^2&\le LV,& |C'|^2&\le4CV,& |z'|^2&\le5zV,\\
 C''&=2\sum_i c_i r_jr_k b_j b_k,&
 -\sqrt{8C}\,V&\le C''\le0 .
\end{align*}
The first two bounds follow by Cauchy--Schwarz using $d_i^2\le d_i$, $c_i\le4$ and $\sum_i r_jr_k(b_j+b_k)^2=V-2\sum_i r_i^2 b_i^2$. Adding square roots gives the third. For squared distances $c_i=\norm{u_j-u_k}^2$, the second derivative equals $-2\norm{\sum_i r_i b_i u_i}^2$. Its magnitude is bounded by $V$ times the Frobenius norm of the symmetric zero-diagonal matrix with entries $c_i\sqrt{r_jr_k}$ off the diagonal. Its squared norm is at most $8C$.

Consequently
\[
 0\le -\frac{\dd^2}{\dd u^2}H(z)=K(z)(z')^2-H'(z)C''
 \le(5/4+\sqrt{8/3})V\le3V ,
\]
where $u$ denotes the line parameter. Use $K\le1/(4z)$ and $C\le\min(z,4/3)$. Below one, $H'(z)\le1/(2\sqrt z)$ follows from $\operatorname{atanh}v\le v/\sqrt{1-v^2}$ for $0\le v<1$, and above one $H'\le1/2$. At zero argument every active deficit and active pair distance vanishes, so the output term stays zero throughout this trace cell.

Along a trace direction $\delta$ put $b_i=\delta_i/t_i-\sum_j r_j\delta_j/t_j$. Now $r_i'=r_i b_i$ at the point of evaluation and $r''=-2(T'/T)r'$. In differentiating the perspective $TH(D(r))$ the $r''$ term therefore cancels the cross term. Its second derivative is $T$ times the affine second derivative above. Since $TV\le\sum_i q_i\delta_i^2/t_i$, discarding nonpositive $Y$ terms and averaging $Z$ gives
\[
 \partial_\delta^2\mathcal A\le\sum_i\delta_i^2/t_i .
\]
Thus $\sum_i\phi(t_i)-\mathcal A$ is convex on the trace cell. The interpolation cost is at most $2(2.1)^2/(8M^2)<19000/R$ by the scalar estimate. This proves $\mathcal A>0$ here.

Finally average over $\nu_s$. When the traces differ, \eqref{eq:scalar2} is strict in sign. If they agree and some states differ, a positive distance stays positive for each finite $a$ in \eqref{eq:shape}. Both deficit cases then give strict positivity. The case $s=0$ forces coincident states. This proves the equality assertion subject to the finite checks below.

\section{Certifying each trace corner}\label{sup:boxes}

At fixed traces the quantities $T,r$ at each output are fixed. The box is $[0,1]^3\times[0,4]^3$ in the order $d_1,d_2,d_3,c_1,c_2,c_3$. All arguments $D(r)$ are affine with nonnegative coefficients. The objective is $\mathcal B-g/R$ for a positive target $g$ and $\mathcal A-19000/R$ for the near-square records, encoded with $g=-19000$. In the latter case we can skip a box entirely within the analytic region $\min_i d_i\ge63/64$.

\subsection{Exclusions and affine corrections}
A necessary inequality $P\le0$ excludes a box when its minimum there is positive. The code uses the three squared triangle inequalities and $D(r)-1\le0$ for $r\in\mathcal P$, clearing denominators by their squares. A box is also excluded if every such $D(r)$ has maximum strictly below one. A faster necessary condition for contact is
\[
 d_+ + (d_+-d_-)/2 + (9/16)\sum_i c_i\ge1,\qquad
 d_+=\max_i d_i,\quad d_-=\min_i d_i .
\]
Every test triple sums to one and has entries between $-1/2$ and $3/2$, so its total negative mass is at most $1/2$. Each positive pair product is at most $9/16$, even for two negative entries. Apply these bounds to a test attaining one. The program uses an upper bound on the left over the box.

If a corner with a low value violates $P\le0$, the program may add $\lambda P$ to the objective, with $\lambda\ge0$. This gives a lower bound on every feasible point and leaves all second derivatives unchanged. The code uses the ratio \texttt{num}/\texttt{worst} on the integer-scaled constraint in \texttt{gap}, rounding each correction down. Only this box test uses the adjusted values.

\subsection{Signed interpolation}
For the $Z$ terms alone replace $H$ below $b=1/8192$ by its tangent at $b$. The resulting function $\widehat H$ gives a lower bound on the signed objective. Its excess over $H$ is largest at zero, where
\[
 H(b)-bH'(b)=\int_0^b uK(u)\dd u\le b/4 .
\]
Its derivative is continuous at $b$, and below $b$ the curvature is zero.

On a box let $\Delta_{qj}$ be the argument increase across the full width of axis $j$. Take a lower bound $k_q$ for $K$ throughout the argument interval for $Y$, and an upper bound for $-\widehat H''$ for $Z$. In coordinates scaled to the unit cube, the second derivative along axis $j$ of the modified objective is bounded above by $8e_j$, where
\begin{equation}\label{eq:edgecost}
 e_j=-\tfrac18\sum_q w_q T k_q \Delta_{qj}^2
\end{equation}
is rounded upward. This uses both signs of curvature before dropping any negative total. At zero arguments use continuity, or a constant term for an identically zero argument.

Given lower bounds $a_0,a_1$ at the two ends of an axis, the lower bound at $u\in[0,1]$ is
\[
 (1-u)a_0+u a_1-4e_j u(1-u).
\]
Thus a box passes if its smallest corner bound covers $\sum_j\max(e_j,0)$. A sharper test replaces each pair by
\[
 \min(a_0,a_1)-\frac{\max(0,4e_j-|a_0-a_1|)^2}{16e_j}
\]
for $e_j>0$, or by its minimum otherwise. This follows by minimizing the quadratic. Repeat for all six axes. At each stage the bound holds uniformly in the eliminated coordinates, because the derivative estimates apply to the original modified objective on the whole box. No derivative of a pointwise minimum is used. Accept if the last lower bound is nonnegative.

Every remaining box splits at an exact dyadic midpoint and both children must pass. Reaching a depth, node or resolution limit without a certificate causes failure. The input files provide targets only. The trees are reconstructed in full on replay.

\begin{center}
\begin{tabular}{@{}lrrrr@{}}
\toprule
Region & Trace cells & Vertex tests & Boxes visited & Max.\ depth\\
\midrule
Ordinary & 1,421 & 1,538 & 85,926,004 & 71\\
Near equal & 136 & 153 & 16,507,323 & 75\\
\midrule
Total & 1,557 & 1,691 & 102,433,327 & 75\\
\bottomrule
\end{tabular}
\end{center}
Trace cells are counted up to symmetry. The regions can use the same trace vertex for different inequalities. The counts include internal nodes and excluded boxes. For each test \texttt{verify.py} checks the flag for success and the full binary tree identity in addition to the coverage conditions of Section~\ref{sup:trace}.

\section{Integer enclosures}\label{sup:integer}

The shape coordinates use units $1/N$ with $N=2^{26}$. The terms, targets and curvature bounds use $1/R=2^{-40}$. The elementary function enclosures use $1/S=2^{-50}$. Signed products use 128-bit intermediates where needed. The only floating estimate needed for a function value seeds a square root, whose two endpoints are checked by squaring integers.

\subsection{Evaluating entropy and curvature}
In \texttt{arb.hpp}, interval operations round lower endpoints down and upper endpoints up. Reduce logarithms by powers of two to $1\le y\le2$, then take twice the odd series for $\operatorname{atanh}((y-1)/(y+1))$ through exponent 35. The tail is at most $18/(8\cdot37\cdot3^{37})<1/S$. The same bounds apply to $\log 2$, reversing the endpoints for negative multipliers.

For $0<z<1/2$ set $u=\sqrt{1-z}$. Use the binary entropy formula and
\[
 \log(1-u)=\log z-\log(1+u),\qquad
 H'(z)=\frac{\log(1+u)-\log(1-u)}{4u}.
\]
At zero use $H(0)=0$. For $|v|=|1-z|\le1/2$, the geometric expansion of the derivative integral gives
\begin{equation}\label{eq:HK}
 H(z)=\log 2-\sum_{j\ge1}\frac{v^j}{2j(2j-1)},\qquad
 K(z)=\sum_{j\ge1}\frac{j v^{j-1}}{2(2j+1)} .
\end{equation}
After 54 terms each absolute tail is below $1/S$. For $z>3/2$ put $u=\sqrt{z-1}$. Now
\[
 H'(z)=\frac{\arctan u}{2u},\qquad H(z)=\log2+u\arctan u-\tfrac12\log z .
\]
Use $\arctan u=2\arctan(u/(1+\sqrt z))$ and the alternating series through exponent 55. The inner argument is checked to be at most $1/2$, so one unit of slack before doubling suffices. Outside the middle range use $K=(1/(2z)-H')/(2(1-z))$ for $z\ge b$. For $z<b$ the value $K(b)$ suffices as a lower bound for $Y$ and as an upper bound for the modified curvature for $Z$.

The program linearly interpolates lower bounds on entropy and uses monotone endpoint bounds for curvature. The meshes in \texttt{check.cpp} are
\[
\begin{array}{c|cccc}
 z &[0,1/1024)&[1/1024,1/64)&[1/64,1/4)&[1/4,5/2]\\ \hline
 \text{step}&2^{-24}&2^{-18}&2^{-16}&2^{-14}.
\end{array}
\]
On $[u,u+h]$, $u>0$, the entropy exceeds its chord by at most $h^2/(32u)$ since $K(z)\le1/(4z)$. On the first interval the excess is at most a quarter of the interpolation gap of $\phi$ by the same curvature comparison, hence at most $h/(4\mathrm e)<h/8$. The code asserts widths below $100000/S$ for the entropy enclosures at the nodes. Allow another $2/R$ for conversion and interpolation.

\subsection{Directed rounding on a box}
In table order the \emph{individual} absolute weights have numerators $5246,2672,2082,4254,4476$ over $30000$. Round $|w_q|T$ down for $Y$ and up for $Z$. For $\mathcal B_0$ use the upper logarithm endpoint for $Y$ and the lower for $Z$, since $0<T\le1$. Each signed term is rounded down and four more units are subtracted. The near-square tests omit $\mathcal B_0$.

Floor the $r_i$ at scale $R$ and floor each product of two resulting approximations again. This loses less than three units per product. Multiplication by coordinates and flooring the six summands understate the argument by at most $(3+3\cdot3\cdot4+6)/R=45/R$. Thus 64 units cover endpoint errors and errors in differences of two such underestimates. For \eqref{eq:edgecost}, the $Y$ terms use a lower bound on squared increase and lower curvature at the enlarged right endpoint. The $Z$ terms use an upper bound on squared increase and upper curvature at the left endpoint. Round signed products upward. Charge the entire tangent excess bound $b/4$ for $Z$ whenever the rounded argument lies below $b$.

Let $\delta=45/R$. Concavity bounds the variation from the argument error by $H(\delta)$. The smaller probability is at most $\delta/2$, giving $H(\delta)\le(\delta/2)(1+\log(2/\delta))<41\delta/2$. If all deficits at a vertex are at least $1/2$, each positive-weight argument before rounding is at least $1/2$ for either arm. The derivative is below one throughout the error interval, and only the coarsest mesh is needed. The variation then costs at most $\delta$.

The true total absolute weight including $T$ is at most two. Directed coefficient rounding is favorable because all entropy estimates and tangent charges are nonnegative. Allow 16 additional units for product rounding. Adding the chord, endpoint and variation costs gives the following conservative integer bounds, verified by \texttt{rounding.py}.
\begin{center}
\begin{tabular}{@{}lrr@{}}
\toprule
Vertex & Error bound in units of $1/R$ & Units subtracted\\
\midrule
General & 18,445 & 65,536\\
All deficits at least $1/2$ & 1,330 & 4,096\\
\bottomrule
\end{tabular}
\end{center}

\paragraph{Ranges and checks.}
The trace denominators are at most $16\cdot8192^2$. The largest $1/(2z)$ used for curvature is 4096. Rounded divisions in the interval routines check a magnitude bound of $8000S$. The entropy chord products are checked to fit signed 64 bits. The table bounds the scaled-back curvature by 2049. A single axis changes the argument by at most one since $r_i\le1$ and $r_jr_k\le1/4$. Including rounding, $|e_j|<520$ in real units. The absolute unadjusted vertex values are below 100. Cleared constraints have coefficients of magnitude at most 324 and integer gaps of magnitude below $6000N$. The multiplier guard bounds the absolute correction by $6000R/32+1$. Successive pair reductions subtract at most $6(520R+1)$ in total. These estimates keep the additions, differences and small multiples in signed 64 bits. Wide products and squares fit signed 128 bits.

The checker reuses the 32 common parent corners and skips coordinates with zero change in a rounded argument. The optional \texttt{audit.sh} recomputes all 64 corners for each output on a sample of 11 jobs with undefined-behavior checking. A separate numerical diagnostic checks 72,448 bins and the 1,691 trace records at 50-digit precision. Neither diagnostic supplies a bound used in the proof.

\section{The qutrit score}\label{sup:witness}

Let $q$ be an actual posterior, including smoothing when present. For the vectors in \eqref{eq:three}, put $u=\sum_i q_i u_i$, $B=\sum_i q_i u_i u_i^T$ and $s=\sum_i q_i^2$. Since $u_i^Tu_j=-1/2$ for $i\ne j$, we have
\[
 \det B=3(1-s)/8,\qquad
 r=u^Tu=(3s-1)/2,\qquad h=u^TBu=\sum_i q_i((3q_i-1)/2)^2.
\]
Indeed $\Tr B=1$ and $\Tr B^2=s+(1-s)/4$. Write
\[
 a=2/5,\quad b=3/40,\quad c=9/20,\quad g=21/100,\quad
 t=2b+c,\quad d=b^2+bc+c^2\det B .
\]
The block $bI+cB$ has trace $t$, determinant $d$ and adjugate $(b+c)I-cB$. Expanding the characteristic determinant of the posterior average in \eqref{eq:three} thus gives the cubic
\[
 X^3-X^2+(d+at-gr)X-\{ad-g[(b+c)r-ch]\}.
\]
All coefficients are rational and invariant within each orbit.

For the vertex and uniform posteriors the spectra are $(0,3/40,37/40)$ and $(3/10,3/10,2/5)$. For each remaining orbit the program \texttt{qutrit\_exact.py} isolates three roots by opposite signs on distinct consecutive-hundredth intervals and bisects each 95 times, stopping at exact roots. If $0<l\le x\le u\le1$ then $u\log l\le x\log x\le l\log u$. After reducing the logarithm to $[1,2]$, the first 36 odd terms rounded down at scale $10^{32}$ require 37 units of upper slack. The geometric tail starting with exponent 73 costs less than one unit. Signed summation of the posterior trace entropies gives the strict bounds
\begin{center}
\begin{tabular}{@{}lrr@{}}
\toprule
$\epsilon$ & Lower score in nats & Upper score in nats\\
\midrule
$0$ & 0.001806994351799180 & 0.001806994351799181\\
$10^{-6}$ & 0.001805934034959950 & 0.001805934034959951\\
\bottomrule
\end{tabular}
\end{center}

\section{The ordinary penalty and its obstruction}\label{sup:ordinary}

We prove Proposition~\ref{prop:penalty} separately. For the unsmoothed equal-trace problem let $W_q$ denote the signed weights after increasing the vertex and uniform masses by $10^{-4}$ each. For trace-one blocks $T=1$ and $r=q$. We need
\[
 \sum_q W_q H(D(q))\ge0 .
\]
The change in this expression is $-10^{-4}I(F;X)$. The common mass of the two arms is $m_0=1.0001$.

\subsection{Cover by simplices}
Order $d_1\ge d_2\ge d_3$ by symmetry. For this calculation we need only the constraints
\[
 0\le d_i\le1,\qquad c_i\ge0,\qquad 3c_i\le2\sum_j c_j,\qquad
 D(p)=\bar d+\tfrac19\sum_i c_i\le1 .
\]
Take $s=\max(d_1,D(p))$. If $s=0$ the claim follows directly. Otherwise \eqref{eq:shape} and \eqref{eq:scaling} reduce us to the two faces $d_1=1$ and $D(p)=1$.

To verify the cover used by \texttt{qubit\_equal.cpp}, express $d$ as a convex combination of rows with $r=0,1,2,3$ initial ones and the other entries zero. The weights are $1-d_1,d_1-d_2,d_2-d_3,d_3$. Row $r$ allows a total distance $\sum c_i$ up to $b_r=3(3-r)$. At full positive distance the direction $c/\sum c_i$ lies in the probability hexagon with entries at most $2/3$. Its six triangles join the center to consecutive permutations
\[
 (210,201,102,012,021,120)/3 ,
\]
where each three-digit string denotes a vector of three coordinates. Use the center and the two endpoints of one such triangle as full-distance columns. On $d_1=1$, use rows 1 and 2 and include a fourth column for zero distance. On $D(p)=1$, use rows 0, 1 and 2 with just the full-distance columns. In both cases row 3 is the common apex.

For clarity, let $\alpha_r$ be the row weights. Divide a line of length $\sum_r b_r\alpha_r$ into consecutive intervals of lengths $b_r\alpha_r$. Independently divide the same line into columns, allocating $\sum c_i$ in the barycentric proportions of the chosen triangle and any unused length to the zero column. For $b_r>0$ divide each intersection length by $b_r$ to get the convex weight of that entry. This recovers both $d$ and $c$. Add the apex with its original weight. If the length vanishes only the apex remains. The occupied entries lie on a monotone path across the rectangular array, extending ties arbitrarily. Each path has five entries before adding the apex. There are $\binom{4}{1}+\binom{4}{2}=10$ paths per triangle and hence 60 initial simplices. At their vertices all arguments are in $[0,3/2]$, as the program checks.

\subsection{Central and curvature tests}
For cells in which all 16 arguments lie within $0.01$ of one, write $D=L+C$ as in Section~\ref{sup:near}. The vertex orbit gives $0.99\le d_i\le1$. With $\alpha,\beta$ as there, put $A=\alpha+10^{-4}$ and $B=\beta$. The signed Taylor remainder for $L$ about $\bar d$ is nonnegative since
\[
 1/6\le K\le1/6+1/396\quad\text{on }[0.99,1],\qquad
 B/6>A(1/6+1/396).
\]
These follow from \eqref{eq:HK} and rational comparison. The weighted sums of $C$ in the two arms are $(m_0-A)\sum c_i/9$ and $(m_0-B)\sum c_i/9$. The signed increment is nonnegative since $0.4975\le H'\le0.5025$ throughout $[0.99,1.01]$ and
\[
 0.4975(m_0-A)>0.5025(m_0-B).
\]

For every other cell use the same tangent replacement and curvature bounds $k_q$ as in Section~\ref{sup:boxes}. Write $x_{iq}$ for the entropy argument at vertex $i$, $f_i\ge0$ for a lower bound on its modified signed sum, and
\[
 e_{ij}=-\sum_q W_q k_q(x_{iq}-x_{jq})^2 .
\]
Require $e_{ij}\le2(f_i+f_j)$ on all edges. For barycentric weights $\lambda_i$ the signed sum is bounded below by
\[
 \sum_i\lambda_i f_i-\tfrac12\sum_{i<j}\lambda_i\lambda_j e_{ij}
 \ \ge\ \sum_i\lambda_i^2 f_i\ge0 .
\]
The first estimate follows by subtracting the bounding curvature quadratics before applying Jensen's inequality and expanding the variance. A failing simplex splits into two at the midpoint of an edge. The floating-point choice of that edge has no role in acceptance.

The checker uses outward intervals of width below $200\cdot2^{-50}$ for arguments, evaluates entropy and curvature directly as in Section~\ref{sup:integer}, and uses the exact cancellation at the all-ones apex. The common weight denominator is $30000$, so the edge test in integer units has factor $60000$ on the right. A replay visits 517,822 nodes with 24 central and 258,917 curvature leaves, maximum depth 49.

\paragraph{Near-constant trace ratios.}
A consequence of the ordinary penalty also follows without the six-variable subdivision. Suppose $0<l\le t_i\le h$. Write $J$ for the information curve of the normalized states and $J^*(z)=(\sum z_i)J(z/\sum z_i)$ with $J^*(0)=0$. This perspective is nonnegative, homogeneous and concave, hence superadditive and coordinatewise nondecreasing. Expanding the block score gives
\[
 -\mathcal B=-\mathcal B_0+\E_Z J^*(q\odot t)-\E_Y J^*(q\odot t)
 \le-\mathcal B_0+(h-l-10^{-4}l)J(p),
\]
where $\odot$ denotes componentwise multiplication. Use $lJ(q)\le J^*(q\odot t)\le hJ(q)$, the ordinary bound and $\E_ZJ(q)\le J(p)$. This suffices when $h/l\le1.0001$.

\paragraph{Unequal traces.}
For the rational example in Proposition~\ref{prop:penalty}, the two eigenvalues at $q$ are
$(T\pm\norm{\sum_i q_i t_i v_i})/2$. The squared norm is rational. The script \texttt{unequal\_exact.py} brackets the norm on a $10^{-26}$ grid by integer squaring and handles a zero eigenvalue exactly. It uses the first 31 odd logarithm terms with 32 units of upper slack at the same scale, then bounds the signed sum and the strictly positive Jensen gap separately before division. This gives the stated ratio for a physical block. The example violates the proposed penalty while its score remains strictly negative.

\paragraph{Additional checks on restricted families.}
The upper bound in Theorem~\ref{thm:qutrit} includes all triples of equal purity within a flag, allowing different purities across flags. The optional files in \texttt{checks/special/} give a shorter, separate subdivision for these triples and a local check on an unequal-purity region containing the example above. They treat the unsmoothed and smoothed laws directly, since pre-averaging can destroy equal purity. Neither restricted computation is needed for the unrestricted theorem.

\end{document}